\documentclass[11pt]{article}

\newcommand{\MyPageWidth}{8.5in}   
\newcommand{\MyPageHeight}{11in}   
\newcommand{\MyMargin}{1in}        
\usepackage[paperwidth=\MyPageWidth, paperheight=\MyPageHeight, margin=\MyMargin]{geometry}
\usepackage[utf8]{inputenc}
\usepackage[T1]{fontenc}
\usepackage{amsmath, amssymb, amsthm}
\usepackage{mathtools}
\usepackage[shortlabels]{enumitem}
\usepackage{booktabs}
\usepackage{xcolor}
\usepackage{natbib}
\usepackage{hyperref}
\hypersetup{colorlinks=true, linkcolor=blue!50!black, citecolor=blue!50!black, urlcolor=blue!50!black}

\newcommand{\R}{\mathbb{R}}
\newcommand{\one}{\mathbf{1}}
\newcommand{\ip}[2]{\langle #1,#2\rangle_u}
\newcommand{\nrm}[1]{\|#1\|_u}
\newcommand{\nrmsq}[1]{\|#1\|_u^2}
\newcommand{\im}[1]{\mbox{$#1$}}  
\newcommand{\simplex}{\Delta(A)}
\newcommand{\ubar}{\bar u}
\DeclareMathOperator*{\argmax}{arg\,max}

\newtheorem{theorem}{Theorem}
\newtheorem{proposition}{Proposition}
\newtheorem{lemma}{Lemma}
\theoremstyle{definition}
\newtheorem{definition}{Definition}
\newtheorem{remark}{Remark}
\title{Stationary Optimality in Dynamic Resource Allocation\\ with Cumulative Fatigue and Congestion}
\author{Ehud Lehrer\\ \normalsize Department of Economics, Durham University, UK}
\date{}

\begin{document}
\maketitle

\begin{abstract}
We study repeated play by identical agents whose payoff from an action declines with the past frequency of that action, both in the agent's own history (fatigue) and in the history of the population (congestion). When should a planner vary action frequencies over time rather than maintain a stationary mix? With long memory and a long-run average payoff criterion, no strategy outperforms the best constant mix, which generally differs from the decentralized equilibrium mix. When memory fades, however, non-stationary strategies can strictly improve payoffs. Varying the mix is also strictly better under long memory when action values are heterogeneous and the planner either is patient but discounts the future or knows the final date. In both cases, the limit value solves a concave program over paths of action frequencies. We extend the base model in three directions. We characterize the optimal finite-horizon path, implement the planner's mix through constant per-use charges in the repeated game, and allow fatigue and congestion to spill over across actions.
\end{abstract}



\section{Introduction}\label{sec:introduction}

Many operational decisions are made repeatedly, and each repetition affects the next. A retailer that runs the same promotion too often makes customers less responsive to it. A service system that relies repeatedly on the same resource reduces the effectiveness of that resource. A natural response is to use an action intensively and then let it rest for a while, using other actions in the meantime. Such a strategy is typically costly to design and implement. A manager therefore needs to know when its benefits justify the effort, and when a simple, steady mix of actions is enough.

We study this question in a model of repeated resource allocation. A planner controls a finite number of identical units, such as stores, servers or sales teams. In every period, each unit chooses one of several actions. The value of an action to a unit falls with the frequency with which that unit has used it in the past (\emph{fatigue}) and with the frequency with which the whole population has used it (\emph{congestion}). The planner may use any strategy, including one that depends on the entire history.

\paragraph{Main findings.} Our main answer is simple. Suppose that customers have long memories and that the horizon has no known end. Then the order in which actions are used does not matter. Only the share of periods given to each action matters.
Consider two schedules that give each action the same share of periods. One alternates between the actions, and the other uses each action in long blocks. With long-memory customers, both schedules earn the same long-run average payoff. Resting an action for a while barely changes how often customers have seen it overall, so its value does not recover.

No strategy can guarantee a higher long-run average payoff than the best constant mix. This holds for any number of players. Moreover, any strategy whose action frequencies converge to this mix attains the same payoff.
The best mix is easy to compute. All actions in use have the same marginal value, so more valuable actions receive larger shares, and low-value actions may not be used at all.
A simple counting rule implements the mix. In each period, the planner runs the action that is furthest behind its target share. The count of every action then stays within a fixed constant of its target.

This answer has limits. Timing starts to matter when customers forget, when the planner discounts the future, and when the end date is known. For each of these three cases, we measure how much timing can add.
\begin{itemize}
\item \textbf{Customers forget.} When memory fades at a constant rate, rotating actions can beat the best constant mix. The gain is at most proportional to the forgetting rate, whatever the number of units, and this bound is tight when forgetting is slow. In our example, a steady mix is within about one percent of any strategy when memory lasts fifty periods or more. When memory lasts only two to five periods, rotation gains between six and seventeen percent.
\item \textbf{The end date is known.} A planner who knows the final date does strictly better than the best constant mix whenever action values differ, however long the horizon. The optimal plan has a simple structure. Actions are first used together, in shares inversely proportional to their values. Actions are then dropped in increasing order of value. The best action takes over at the end, when adding frequency is cheapest on average.
\item \textbf{The planner discounts.} A patient planner who gives more weight to early periods also benefits from varying the mix whenever action values differ. In this case, as in the case of a known end date, the limiting value solves a concave program over paths of action frequencies.
\end{itemize}

\paragraph{Decentralization.} Identical units can do no better than to share the same frequencies, so the planner's problem is as simple for many units as it is for one. The number of units matters for decentralization. A unit that takes the population's behavior as given ignores the congestion that its choices impose on others, and it therefore over-uses the valuable actions. We give the resulting mix in closed form and show that the welfare loss grows only with the square of the strength of congestion. A fixed per-use charge on each action restores the planner's mix as an equilibrium of the repeated game. This charge is a Pigouvian tax equal to the marginal congestion damage. Headquarters can therefore steer local managers with internal prices instead of dictating their choices.

\paragraph{Managerial implications.} When customers have long memories and the horizon is long with no known end, effort is better spent on getting the share of each action right than on designing elaborate schedules. Internal per-use charges are then enough to align local decisions. Elaborate timing pays when customers forget quickly, when early payoffs weigh more than later ones, or when the horizon has a known end. A simple check tells the planner which case applies. With long memory, a known end date or discounting makes timing pay exactly when the values of the actions differ. When customers forget, the gain from timing depends on how fast they forget, and it can arise even when all actions have the same value. When actions interact, so that using one wears out a similar one, the exact condition under which timing pays changes, and we characterize the new condition. Section~\ref{sec:or_application} illustrates all of these effects with a promotion-planning example. In this example, store autonomy costs about 1.5\% of margin, equal rotation loses about 6.7\%, and a myopic rule loses about 5.1\%.

\paragraph{Relation to the literature.} The paper relates to three streams of work. The first is the revenue management literature on demand that depends on pricing history through a reference level, studied by \citet{greenleaf1995impact} and \citet{popescu2007dynamic}. Our cumulative state is the full-memory case. Our contribution is to determine the exact value of the planner's problem and the conditions under which pulsing helps. The second stream studies bandit models with recharging, rotting or blocked arms \citep{levine2017rotting, kleinberg2018recharging, basu2019blocking}. These papers seek learning guarantees for unknown reward processes, whereas we take the model as known and characterize the optimum. The closest paper to ours is \citet{ashkenazi_taste}, who study a single decision maker whose payoff from an action falls with its past frequency. They show that a stationary strategy is optimal under the $\liminf$ criterion. With one unit and no congestion, our main result recovers this finding. They also study a decision maker who discounts both future payoffs and past use, and show that a stationary strategy is nearly optimal when the decision maker is patient and memory is long. Our bound for geometric memory (Theorem~\ref{thm:discount}(a)) is in the same spirit and quantifies the gap. When all past use counts equally, the conclusion changes, and a patient planner who discounts strictly gains from varying the mix whenever action values differ (Theorem~\ref{thm:discount}(d)). Beyond this comparison, our focus is on many units linked by congestion, the cost of decentralized choice and the charge that removes it, the size of the gain from non-stationary play under fading memory, and the optimal path when the final date is known. The third stream is the classical analysis of congestion \citep{pigou1920economics, roughgarden2002bad}. Our results on the welfare loss of selfish choice and its removal by Pigouvian charges echo this analysis in a repeated setting with a state variable.

\paragraph{Outline.} Section~\ref{sec:or_application} presents the promotion-planning example. Section~\ref{sec:model} formalizes the model, and Section~\ref{sec:stationary} solves the stationary benchmarks. Section~\ref{sec:optimality} establishes when a steady mix is optimal and when it is not. Section~\ref{sec:extensions} presents the extensions, and Section~\ref{sec:discussion} concludes.

\section{Promotion Planning with Long-Memory Customers}\label{sec:or_application}

This section motivates the analysis with one instance of the problem and reports what our results imply for it.

\paragraph{Setting.} In every period, each of a retailer's $N$ stores chooses one promotion mechanic from a menu $A$, such as a loyalty bonus, a coupon or a bundle. Mechanic $a$ has a baseline margin of $u(a)$ per store-period, in thousand dollars. Customers with a long relationship judge a mechanic against how often they have seen it. Its margin therefore falls with the store's own past share of that mechanic (habituation, $\gamma$) and with the brand-wide share across the $N$ stores (erosion, $\delta$). A store that uses mechanic $a$ in period $t$ earns $u(a)\bigl(1-\gamma\,p_{i,t}(a)-\delta\,\bar p_t(a)\bigr)$, where $p_{i,t}(a)$ is the share of its past periods in which it ran $a$, and $\bar p_t(a)$ is the average of these shares over the stores. Headquarters chooses the strategies of all stores. Stores left on their own choose the mechanic that maximizes their own margin. The number of stores is fixed and enters through $\delta$, since more stores sharing the same customers means larger erosion. We do not calibrate $\gamma,\delta$ to data, so the numbers are illustrative. The question is the one studied in the reference-price literature. Should promotions be pulsed, or is a steady frequency best?

\paragraph{Example.} Take $m=3$, $u=(3,2,1)$, $\gamma=0.3$, $\delta=0.4$. If every store runs the mechanics in fixed long-run shares $y$, the margin per store-period tends to $\Phi(y)=\sum_au(a)y(a)\bigl(1-(\gamma+\delta)y(a)\bigr)$. The best such mix is $y^*=(0.506,0.403,0.091)$, which uses all three mechanics. A store that takes the brand-wide shares as given settles instead on $x^*=(0.600,0.400,0)$. It drops the lowest-margin mechanic and over-uses the best one. Section~\ref{sec:stationary} gives both mixes in closed form (equation~\eqref{eq:waterfilling}, with $y^*=x_{1.4}$ and $x^*=x_{1.0}$).

Table~\ref{tab:example} compares the two mixes with two rules that are common in practice. The first rotates the mechanics equally. The second chooses, in each period, the mechanic with the best current margin.

\begin{table}[ht]
\centering
\begin{tabular}{lccc}
\toprule
Policy & Mechanic shares & Long-run margin $\Phi$ & \% of optimum\\
\midrule
Headquarters, stationary $y^*$ & $(.506,.403,.091)$ & $1.644$ & $100.0$\\
Store autonomy $x^*$ & $(.600,.400,0)$ & $1.620$ & $98.5$\\
Equal rotation $1,2,3,1,2,3,\dots$ & $(.333,.333,.333)$ & $1.533$ & $93.3$\\
Myopic (best current margin) & $(.686,.314,0)$ & $1.560$ & $94.9$\\
\bottomrule
\end{tabular}
\caption{Policies in the example. Margins are the long-run values $\Phi$, in thousand dollars per store-period.}
\label{tab:example}
\end{table}

Store autonomy costs $0.024$ per store-period ($1.5\%$), far below the bound $\delta^2\ubar/(2\gamma+\delta)=0.48$ of Proposition~\ref{prop:stationary}(4). The per-use charge of Proposition~\ref{prop:stationary}(5) is $\tau=\delta u(a)y^*(a)=(0.608,0.322,0.036)$ per use. It is an internal trade-promotion fee that acts as a Pigouvian tax (Remark~\ref{rem:pigou}) and restores $y^*$ as the stores' own optimum. A store that also accounts for its own weight $1/N$ in the brand-wide shares pays $(1-1/N)\,\tau$ (Proposition~\ref{prop:dynamic_toll}). Equal rotation loses $6.7\%$. This loss comes from ignoring the heterogeneity in $u$ and not from rotating as such. The myopic rule loses $5.1\%$ because it ignores the future cost of the frequency that it builds up.

\paragraph{All strategies.} No strategy profile guarantees a long-run margin above $\Phi(y^*)$ (Theorem~\ref{thm:main}(a)). Any profile whose mechanic frequencies converge to $y^*$ attains this margin, and one counter per mechanic is enough to implement such a profile. At period $t$, run a mechanic that attains $\max_{a\in A}\bigl[t\,y^*(a)-n_{t-1}(a)\bigr]$, where the maximum is taken over all mechanics $a\in A$ and $n_{t-1}(a)$ counts past uses of $a$. The counts then stay within $m$ of their targets (Lemma~\ref{lem:tracking}). In the example, this strategy yields $1.648$, $1.645$ and $1.644$ at $T=10^3,10^4,2\times10^5$. Stores can run it with different phases.

\paragraph{When timing matters.} Suppose that customers forget gradually. Under \emph{geometric memory} with rate $\theta\in(0,1]$, where a small $\theta$ means a long memory, the share that a store's customers remember is updated each period by $p_{t+1}=p_t+\theta\,(e_{a_t}-p_t)$. Here $e_{a_t}$ is the unit vector of the mechanic run in period $t$. The brand-wide share is updated in the same way. We call this case geometric memory because the weights on past actions follow a geometric distribution. The updating rule is the one used in exponential smoothing. (The baseline of this paper, in which all past periods count equally, is the case $\theta_t=1/t$.) For geometric memory with rate $\theta$, Table~\ref{tab:memory} compares the cap $\theta\kappa_\theta(\gamma+\delta)\ubar$ of Theorem~\ref{thm:expmemory} with the best periodic strategies that we found numerically.

\begin{table}[ht]
\centering
\begin{tabular}{rcc}
\toprule
Memory $1/\theta$ & Best periodic gain found (\%) & Guaranteed bound (\%)\\
\midrule
2 & $16.6$ & $42.6$\\
5 & $5.9$ & $10.6$\\
10 & $2.9$ & $4.7$\\
20 & $1.4$ & $2.2$\\
50 & $0.56$ & $0.87$\\
100 & $0.27$ & $0.43$\\
\bottomrule
\end{tabular}
\caption{Gain over $\Phi(y^*)=1.644$ under geometric memory. Column 2 reports the best of the periodic strategies with period up to $32$, which is a lower bound on the optimal gain. Column 3 reports $\theta\kappa_\theta(\gamma+\delta)\ubar/\Phi(y^*)$, rounded.}
\label{tab:memory}
\end{table}

With a memory of fifty periods or more, the stationary mix is within about $0.6\%$ of the best periodic strategy found and within $0.9\%$ of any strategy profile. With a memory of two to five periods, periodic strategies gain $6\%$ to $17\%$, and timing matters.

With long-memory customers, a patient headquarters that discounts future margins earns $1.704$ in the limit, about $3.7\%$ above $\Phi(y^*)$ (Theorem~\ref{thm:discount}).

A known end date is worth more. By Theorem~\ref{thm:finite}, the best average margin over a horizon of $T$ periods tends to $1.769$, which is $7.6\%$ above $\Phi(y^*)$. The optimal strategy has three phases (Section~\ref{sec:path_structure}). For roughly the first $19\%$ of the horizon, it runs the mechanics in shares $(.18,.27,.55)$, inversely proportional to their margins. From then until about $62\%$ of the horizon, it runs them in shares $(.40,.60,0)$. For the last $38\%$, when added frequency costs least on average, it runs only the highest-margin mechanic. The gain does not contradict Theorem~\ref{thm:main}, because each horizon needs its own strategy.

\section{The Model}\label{sec:model}

We now formalize the problem of Section~\ref{sec:or_application}, with stores as players and mechanics as actions. Let $\{1,\dots,N\}$ be a finite set of symmetric players and $A=\{1,\dots,m\}$ a finite set of actions {(with $m\ge2$ to avoid the trivial single-action case)}, with $\simplex=\{x\in\R^m_+:\sum_ax(a)=1\}$. Fix $u\in\R^m_{++}$ and write $G_u=\operatorname{diag}(u)$, $\ubar=\max_au(a)$, \im{\ip{x}{y}=x^\top G_uy=\sum_au(a)x(a)y(a)} and \im{\nrmsq{x}=\ip{x}{x}}. Here $G_u$ is the diagonal matrix of action values, and $\ubar$ is the largest value. The inner product weights each action by its value, so that $\nrmsq x$ measures what a mix $x$ loses through repetition.
For $x\in\simplex$, $\nrmsq{x}\le\ubar$ and $\ip{x}{\one}\le\ubar$. A \emph{joint trajectory} is $\mathbf a=(a_{i,t})_{i\le N,\,t\ge1}$ with $a_{i,t}\in A$. Player $i$'s state $p_{i,t}\in\simplex$ evolves by
\begin{equation}\label{eq:state_step}
p_{i,t+1}=p_{i,t}+\theta_t\bigl(e_{a_{i,t}}-p_{i,t}\bigr),\qquad p_{i,1}\in\simplex\ \text{arbitrary},
\end{equation}
where $e_a$ is the unit vector of action $a$. The state $p_{i,t}$ summarizes the player's past use of the actions, and the step size $\theta_t$ is the weight that the latest action receives in the state. In the baseline model $\theta_t=1/t$, so that $p_{i,t}(a)=\frac1{t-1}\sum_{s<t}\mathbf 1_{\{a_{i,s}=a\}}$ is the empirical frequency before period $t\ge2$. The case of \emph{geometric memory} is $\theta_t\equiv\theta$. When $\theta$ is fixed over time, a value of $\theta$ close to $0$ means a long memory of the past. Unrolling \eqref{eq:state_step} shows that an action taken $k$ periods before $t$ has weight $\theta(1-\theta)^{k-1}$ in the state $p_t$, as in a geometric distribution with parameter $\theta$. This weight decays slowly when $\theta$ is small, so the effective memory is of order $1/\theta$ periods. Conversely, $\theta$ close to $1$ means a short memory, and $\theta=1$ means that only the latest action counts. The population state $\bar p_t=\frac1N\sum_ip_{i,t}$ is the average of the players' states.

\paragraph{Strategies.} Before period $t$, every player observes the past actions of all players. A \emph{pure strategy} of player $i$ assigns an action in $A$ to every history $(a_{j,s})_{j\le N,\,s<t}$, $t\ge1$. A profile of pure strategies generates one joint trajectory, called its play, and every joint trajectory is the play of some profile. Hence a supremum over pure strategy profiles is a supremum over joint trajectories $\mathbf a$. A strategy is \emph{oblivious} if it depends only on the player's own past actions. By induction, a pure oblivious strategy generates the same sequence of actions whatever the other players do, so we identify it with that sequence (an open-loop strategy). Bounds that hold for every joint trajectory also hold for every realized play of mixed strategies. Finally, \emph{stationary play} means play at a constant mix. Under cumulative memory, this means that action frequencies converge to that mix, since the order of the actions then does not matter in the long run (Theorem~\ref{thm:main}). Under geometric memory the order does matter. There, stationary play means i.i.d.\ draws from a constant mix, and a deterministic rotation counts as non-stationary even though its frequencies converge. This notion should not be confused with the stationary strategies of stochastic games, which depend only on the current state and may well produce cycles.

\begin{definition}[Stage payoff]
Let $\gamma\in(0,1)$ (fatigue), $\delta\ge0$ (congestion), $\gamma+\delta<1$. Player $i$'s payoff in period $t$ is
\[
u_{i,t}=\bigl(1-\gamma\,p_{i,t}(a_{i,t})-\delta\,\bar p_t(a_{i,t})\bigr)u(a_{i,t})\in(0,\ubar].
\]
\end{definition}

Let $U_i^T=\frac1T\sum_{t\le T}u_{i,t}$ be player $i$'s average payoff over $T$ periods, and let $\bar U^T=\frac1N\sum_iU_i^T$ be the average of these payoffs over the players. The planner evaluates a trajectory by $\liminf_T\bar U^T$. If player $i$'s frequencies converge to $x_i$ and the population's frequencies converge to $\bar x$, her long-run payoff is $\Pi(x_i,\bar x)=\ip{x_i}{\one}-\gamma\nrmsq{x_i}-\delta\ip{x_i}{\bar x}$. The \emph{welfare potential} is \im{\Phi(x):=\Pi(x,x)=\ip{x}{\one}-(\gamma+\delta)\nrmsq{x}>0}. Thus $\Pi(x_i,\bar x)$ is the value of player $i$'s mix minus her fatigue and congestion losses, and $\Phi(x)$ is the payoff per period when every player uses the mix $x$.

\begin{definition}[Stationary equilibrium]
$x^*\in\simplex$ is a symmetric stationary equilibrium if $x^*=\argmax_{x\in\simplex}\Pi(x,x^*)$.
\end{definition}
This is the equilibrium of the stationary game in which players choose long-run frequencies. It serves as a decentralized benchmark and is not a claim about the repeated game.

\section{Stationary Benchmarks}\label{sec:stationary}

For $\alpha>0$, let $x_\alpha$ be the unique maximizer over $\simplex$ of $\ip{x}{\one}-\frac\alpha2\nrmsq{x}$. The parameter $\alpha$ is the strength of the penalty on repetition. The larger it is, the more evenly $x_\alpha$ spreads over the actions. The first-order condition for $x_\alpha$ is the variational inequality $(G_u\one-\alpha G_ux_\alpha)^\top(\zeta-x_\alpha)\le0$ for all $\zeta\in\simplex$, and the solution is
\begin{equation}\label{eq:waterfilling}
x_\alpha(a)=\frac1\alpha\Bigl(1-\frac{\sigma_\alpha}{u(a)}\Bigr)^+,\qquad\sigma_\alpha\in\R\ \text{the unique root of }\textstyle\sum_ax_\alpha(a)=1 .
\end{equation}
The number $\sigma_\alpha$ is the marginal value shared by all actions in use, and $(\cdot)^+$ denotes the positive part.
To derive \eqref{eq:waterfilling}, let $\sigma_\alpha$ be the multiplier of the constraint $\sum_ax(a)=1$. The optimality conditions state that the marginal value $u(a)\bigl(1-\alpha\,x(a)\bigr)$ equals $\sigma_\alpha$ if $x(a)>0$ and is at most $\sigma_\alpha$ if $x(a)=0$. Solving for $x(a)$ gives \eqref{eq:waterfilling}. The sum $\sum_a\frac1\alpha(1-\sigma/u(a))^+$ is continuous in $\sigma$, strictly decreasing while positive, unbounded as $\sigma\to-\infty$, and zero at $\sigma=\ubar$. Hence exactly one $\sigma$ makes it equal to $1$. When $x_\alpha$ has full support, summing \eqref{eq:waterfilling} over $a$ gives $\alpha=m-\sigma_\alpha\sum_au(a)^{-1}$, that is, $\sigma_\alpha=(m-\alpha)/\sum_au(a)^{-1}$.

\begin{proposition}\label{prop:stationary}
\begin{enumerate}[(1)]
\item The symmetric stationary equilibrium exists, is unique, and equals $x^*=x_{2\gamma+\delta}$.
\item $\Phi$ is strictly concave with unique maximizer $y^*=x_{2(\gamma+\delta)}$.
\item If $x^*=y^*$ and $\delta>0$, then $u$ is constant on the support of $x^*$. If $u$ is constant, then $x^*=y^*=(1/m,\dots,1/m)$ for all $\gamma,\delta$.
\item $\nrm{x^*-y^*}\le\frac{\delta}{2\gamma+\delta}\nrm{y^*}$ and $0\le\Phi(y^*)-\Phi(x^*)\le\frac{\delta^2\ubar}{2\gamma+\delta}$, where $\Phi(y^*)-\Phi(x^*)>0$ if and only if $x^*\ne y^*$. Hence the price of anarchy $\Phi(y^*)/\Phi(x^*)\to1$ as $\delta\to0$.
\item (Decentralization.) If each player pays a per-use charge $\tau(a)=\delta\,u(a)\,y^*(a)$ in the stationary game, then $y^*$ is a symmetric stationary equilibrium of the game with the charge.
\end{enumerate}
\end{proposition}

\noindent\emph{Intuition and implication.} A player who chooses on her own takes into account her own fatigue but not the congestion that her choices impose on others. She therefore concentrates too much on the valuable actions, and $x^*$ is more concentrated than $y^*$. A per-use charge, which is a Pigouvian tax (Remark~\ref{rem:pigou}), makes the individual optimum coincide with the planner's mix. The planner can thus set internal prices and need not dictate the choices of local decision makers.

\begin{proof}
(1) For fixed $\bar x$, the function $\Pi(\cdot,\bar x)$ has Hessian $-2\gamma G_u$. This matrix is negative definite, because it is diagonal with negative diagonal entries $-2\gamma u(a)$. Hence $\Pi(\cdot,\bar x)$ is strictly concave, and the best response is unique. A mix $x$ is a best response if and only if \im{(G_u\one-2\gamma G_ux-\delta G_u\bar x)^\top(\zeta-x)\le0} for all \im{\zeta\in\simplex}. An equilibrium is a fixed point $\bar x=x$. Substituting gives \im{\bigl(G_u\one-(2\gamma+\delta)G_ux\bigr)^\top(\zeta-x)\le0} for all \im{\zeta\in\simplex}, which is the first-order condition of the strictly concave program $\max_{\simplex}\ip{x}{\one}-\frac{2\gamma+\delta}2\nrmsq{x}$. Its unique solution is $x_{2\gamma+\delta}$.

(2) We have $\Phi(x)=\ip{x}{\one}-\frac\alpha2\nrmsq{x}$ with $\alpha=2(\gamma+\delta)$. This function is strictly concave, and by definition its maximizer is $x_{2(\gamma+\delta)}$.

(3) Suppose that $x^*=y^*=x$ with support $B$, and let $\alpha_1=2\gamma+\delta$ and $\alpha_2=2\gamma+2\delta$, so that $\alpha_1\ne \alpha_2$ when $\delta>0$. By \eqref{eq:waterfilling}, there are constants $\sigma_1,\sigma_2$ such that, for every $a\in B$, \im{u(a)\bigl(1-\alpha_1x(a)\bigr)=\sigma_1} and \im{u(a)\bigl(1-\alpha_2x(a)\bigr)=\sigma_2}. Subtracting gives $(\alpha_2-\alpha_1)\,u(a)x(a)=\sigma_1-\sigma_2$. Hence $u(a)x(a)$ is constant on $B$. The first equation then shows that $u(a)$ is constant on $B$ as well. Conversely, if $u\equiv u_0$, then the marginal values at the uniform distribution are equal across actions, so this distribution satisfies both first-order conditions.

(4) Let $\alpha_1,\alpha_2$ be as above and $d=y^*-x^*$. The first-order condition of $x^*$, evaluated at $\zeta=y^*$, and that of $y^*$, evaluated at $\zeta=x^*$, read \im{\ip{\one-\alpha_1x^*}{d}\le0} and \im{\ip{\one-\alpha_2y^*}{-d}\le0}. Adding these inequalities gives $\ip{\alpha_2y^*-\alpha_1x^*}{d}\le0$. Now write $\alpha_2y^*-\alpha_1x^*=\alpha_1d+(\alpha_2-\alpha_1)y^*=\alpha_1d+\delta y^*$. It follows that \im{\alpha_1\nrmsq d\le-\delta\,\ip{y^*}{d}\le\delta\nrm{y^*}\nrm d}, where the last step is the Cauchy--Schwarz inequality. This proves the first bound.

Consider now the welfare loss. Since $\Phi$ is quadratic, its second-order expansion around $x^*$ is exact, that is, \im{\Phi(y^*)-\Phi(x^*)=\ip{\one-2(\gamma+\delta)x^*}{d}-(\gamma+\delta)\nrmsq{d}}. Since $2(\gamma+\delta)=\alpha_1+\delta$, the linear term equals $\ip{\one-\alpha_1x^*}{d}-\delta\ip{x^*}{d}$, and its first part is nonpositive by the first-order condition of $x^*$. Dropping the nonpositive terms and using the first bound, we obtain
\[
\Phi(y^*)-\Phi(x^*)\le\delta\nrm{x^*}\nrm d\le\frac{\delta^2}{2\gamma+\delta}\nrm{x^*}\nrm{y^*}\le\frac{\delta^2\ubar}{2\gamma+\delta}.
\]
The difference is nonnegative because $y^*$ maximizes $\Phi$, and positive if $x^*\ne y^*$ because the maximizer is unique. Finally, $\Phi(x)\ge(1-\gamma-\delta)\ip{x}{\one}\ge(1-\gamma-\delta)\min_au(a)$ for all $x\in\simplex$. Thus $\Phi(x^*)$ stays bounded away from zero as $\delta\to0$, and the price of anarchy tends to $1$.

(5) Under the charge, the best response to $\bar x=y^*$ is characterized by $(G_u\one-2\gamma G_ux-\delta G_uy^*-\tau)^\top(\zeta-x)\le0$ with $\tau=\delta G_uy^*$. At $x=y^*$ the vector in parentheses is $G_u\one-2(\gamma+\delta)G_uy^*$, which is the gradient of $\Phi$ at $y^*$. The inequality therefore coincides with the first-order condition of $y^*$ for $\Phi$, and it holds for all $\zeta\in\simplex$. Hence $y^*$ is a best response to itself.
\end{proof}

\begin{remark}[The per-use charge as a Pigouvian tax]\label{rem:pigou}
A Pigouvian tax sets the price of an activity equal to the marginal damage that it inflicts on others, evaluated at the efficient allocation. The charge $\tau(a)=\delta u(a)y^*(a)$ has this form. Fatigue is not taxed, because it is borne by the player who causes it and is already part of her own payoff. Congestion is the externality. Suppose that player $i$ raises her frequency of action $a$ by $\mathrm dx$. The population frequency of $a$ then rises by $\mathrm dx/N$. Each other player uses $a$ with frequency $y^*(a)$ at the planner's mix and therefore loses $\delta u(a)y^*(a)\,\mathrm dx/N$. Summed over the $N-1$ other players, the damage per use is $\delta(1-1/N)u(a)y^*(a)$. This is the charge $\tau_N(a)$ of Proposition~\ref{prop:dynamic_toll}. It tends to $\tau(a)$ when players are negligible ($N\to\infty$) or take the population frequencies as given, as in Proposition~\ref{prop:stationary}. The same comparison appears in the marginal values. The planner's marginal value is $u(a)\bigl(1-2(\gamma+\delta)x(a)\bigr)$, and a player's own is $u(a)\bigl(1-2\gamma x(a)-\delta\bar x(a)\bigr)$. At $\bar x=x$ they differ by exactly $\delta u(a)x(a)$, which is the congestion that the player ignores.

As in Pigou's classical case, the tax is set at the efficient allocation, so it depends on $y^*$ and not on the equilibrium $x^*$. The tax is high for valuable actions that are widely used, because each use of such an action does the most damage. It is zero for actions that the planner leaves unused. The revenue is a transfer and does not enter $\Phi$.
\end{remark}

\begin{remark}[The price of anarchy]\label{rem:poa}
The price of anarchy $\Phi(y^*)/\Phi(x^*)$ equals $1$ when there is no congestion ($\delta=0$) or when all actions have the same value. The difference $\Phi(y^*)-\Phi(x^*)$ is at most of order $\delta^2$. In the example of Section~\ref{sec:or_application}, the ratio is about $1.015$. In $x^*$, each player takes the population frequencies as given. If instead each of the $N$ players also accounts for her own weight $1/N$ in these frequencies, the symmetric Nash equilibrium is $x_{2\gamma+\delta(1+1/N)}$. This mix equals $y^*$ when $N=1$ and tends to $x^*$ as $N\to\infty$.
\end{remark}

\section{When Is Stationary Play Optimal?}\label{sec:optimality}
\subsection{An exact identity}

Write $x_{i,t}=e_{a_{i,t}}$, $\bar x_t=\frac1N\sum_ix_{i,t}$, $U_t=\frac1N\sum_iu_{i,t}$, $V_t=\frac1N\sum_i\nrmsq{p_{i,t}-\bar p_t}$ and
\[
Q_t=\ip{\bar p_t}{\one}-\frac{\gamma+\delta}2\nrmsq{\bar p_t}-\frac\gamma2V_t .
\]
Here $x_{i,t}$ is the action played, written as a unit vector, and $U_t$ is the average payoff in period $t$. The term $V_t$ measures the dispersion of the players' states, and $Q_t$ is a potential that depends only on the current states. Since $0\le\ip{\bar p_t}{\one}\le\ubar$, $\nrmsq{\bar p_t}\le\ubar$, $0\le V_t\le\ubar$ and $\gamma+\delta<1$, we have $|Q_t|\le2\ubar$.

\begin{lemma}[Exact identity]\label{lem:identity}
Under \eqref{eq:state_step}, for every joint trajectory and every $t\ge1$,
\[
U_t=\Phi(\bar p_t)-\gamma V_t+\frac{Q_{t+1}-Q_t}{\theta_t}+R_t,\qquad0\le R_t\le\theta_t(\gamma+\delta)\ubar .
\]
\end{lemma}

The first term is the payoff at a frozen population mix. The second is the loss from differences between players, and the third is the effect of moving the states. The last term, $R_t$, is a remainder that is due to the discrete size of the steps.

\begin{proof}
The idea is to express each payoff term through the current state and the change in the state. Put $\dot p_i=p_{i,t+1}-p_{i,t}=\theta_t(x_{i,t}-p_{i,t})$, so that $x_{i,t}=p_{i,t}+\dot p_i/\theta_t$. The linear part of the payoff is then
\begin{equation}\label{eq:lin}
\ip{x_{i,t}}{\one}=\ip{p_{i,t}}{\one}+\frac{\ip{p_{i,t+1}}{\one}-\ip{p_{i,t}}{\one}}{\theta_t}.
\end{equation}
For the quadratic part, $\nrmsq{p+\dot p}=\nrmsq p+2\ip{\dot p}{p}+\nrmsq{\dot p}$ gives
\[
\ip{\dot p_i}{p_{i,t}}=\tfrac12\bigl(\nrmsq{p_{i,t+1}}-\nrmsq{p_{i,t}}-\nrmsq{\dot p_i}\bigr),
\]
where $\nrmsq{\dot p_i}=\theta_t^2\nrmsq{x_{i,t}-p_{i,t}}$. Since $\ip{x_{i,t}}{p_{i,t}}=\nrmsq{p_{i,t}}+\ip{\dot p_i}{p_{i,t}}/\theta_t$, we obtain
\begin{equation}\label{eq:quad}
\ip{x_{i,t}}{p_{i,t}}=\nrmsq{p_{i,t}}+\frac{\nrmsq{p_{i,t+1}}-\nrmsq{p_{i,t}}}{2\theta_t}-\frac{\theta_t}2\nrmsq{x_{i,t}-p_{i,t}} .
\end{equation}
The average state $\bar p$ obeys \eqref{eq:state_step} with $\bar x_t$ in place of $e_{a_{i,t}}$. Hence \eqref{eq:quad} also holds for the pair $(\bar x_t,\bar p_t)$.

Player $i$'s payoff is $u_{i,t}=\ip{x_{i,t}}{\one}-\gamma\ip{x_{i,t}}{p_{i,t}}-\delta\ip{x_{i,t}}{\bar p_t}$. When we average over $i$, the last term becomes $\delta\ip{\bar x_t}{\bar p_t}$. We now substitute \eqref{eq:lin}, together with \eqref{eq:quad} for each player and for the averages, and use \im{\frac1N\sum_i\nrmsq{p_{i,t}}=\nrmsq{\bar p_t}+V_t}. This produces three groups of terms. The terms without differences are \im{\ip{\bar p_t}{\one}-\gamma\bigl(\nrmsq{\bar p_t}+V_t\bigr)-\delta\nrmsq{\bar p_t}=\Phi(\bar p_t)-\gamma V_t}. The difference terms are $1/\theta_t$ times the increment from $t$ to $t+1$ of \im{\ip{\bar p_t}{\one}-\frac\gamma2\bigl(\nrmsq{\bar p_t}+V_t\bigr)-\frac\delta2\nrmsq{\bar p_t}=Q_t}. The remaining terms are
\[
R_t=\frac{\theta_t}2\Bigl(\gamma\,\tfrac1N\sum_i\nrmsq{x_{i,t}-p_{i,t}}+\delta\nrmsq{\bar x_t-\bar p_t}\Bigr)\ge0 .
\]
This proves the identity. To bound $R_t$, let $\|\cdot\|_2$ and $\langle\cdot,\cdot\rangle$ denote the Euclidean norm and inner product. Every $x,p\in\simplex$ satisfy
\[
\nrmsq{x-p}\le\ubar\,\|x-p\|_2^2=\ubar\bigl(\|x\|_2^2+\|p\|_2^2-2\langle x,p\rangle\bigr)\le2\ubar .
\]
Hence $R_t\le\theta_t(\gamma+\delta)\ubar$.
\end{proof}

\paragraph{How the identity controls every trajectory.}
Lemma~\ref{lem:identity} splits the payoff of each period into a static part, a change in the potential, and a remainder. Each part satisfies a simple bound.
\begin{itemize}
\item \emph{The static part cannot gain.} Since $V_t\ge0$ and $y^*$ maximizes $\Phi$, we have $\Phi(\bar p_t)-\gamma V_t\le\Phi(y^*)$ in every period.
\item \emph{The remainder is small.} It satisfies $0\le R_t\le\theta_t(\gamma+\delta)\ubar$. It is negligible on average when $\theta_t=1/t$. When $\theta_t\equiv\theta$, it is of order $\theta$, which is the source of the gain in Theorem~\ref{thm:expmemory}.
\item \emph{The change in the potential is the only possible source of gain.} The potential $Q_t$ is like a stock that the planner builds up, and raising it increases the payoff of the period. However, $|Q_t|\le2\ubar$, so the stock cannot be raised forever. When the periods are added up, the increments cancel. For constant $\theta$, the sum is exactly $(Q_{T+1}-Q_1)/\theta$. For $\theta_t=1/t$, the weighted sum is $T\,Q_{T+1}-\sum_{t\le T}Q_t$. Hence a gain from raising the stock is a loan against the future, and it has to be repaid.
\end{itemize}
Together, the three parts give at most $\Phi(y^*)$ on average over long horizons. The proof of Theorem~\ref{thm:main}(a) carries out this argument. The bound concerns what a trajectory guarantees at all late dates. A planner who knows the final date $T$ can arrange to be paid at that date, which is the source of the gain in Theorem~\ref{thm:finite}.

\subsection{Strategies as paths}

Let $s$ denote rescaled time. For a horizon $T$, period $t$ corresponds to $s=t/T$. In what follows, $z(s)$ is the total time spent on each action up to time $s$, $p(s)=z(s)/s$ is the average mix up to that time, and $x(s)$ is the mix played at time $s$. We call $p:(0,\infty)\to\simplex$ an \emph{admissible path} if $z(s)=sp(s)$, with $z(0)=0$, is nondecreasing in each component. Since the components of $z(s)$ sum to $s$, the function $z$ is then $1$-Lipschitz in the $\ell_1$ norm, and $x=z'\in\simplex$ almost everywhere. Let $\mathcal P$ be the set of admissible paths, and let $\mathcal P_1$ be the set of their restrictions to $(0,1]$. Both sets are convex. By the Arzel\`a--Ascoli theorem, every sequence of admissible functions $z$ has a subsequence that converges uniformly on compact sets to an admissible one.

The next lemma shows that play can be converted into paths and paths into play. In the lemma, $h$ is the length of one period in rescaled time.

\begin{lemma}[Strategies and paths]\label{lem:tracking}
Let $\theta_t=1/t$ and $h>0$.
\begin{enumerate}[(a)]
\item For any joint trajectory, let $n_t(a)$ be the number of periods up to $t$ in which $a$ was used, averaged over the players. Let $z_h(th)=h\,n_t$, with linear interpolation between these points. Then $p_h(s)=z_h(s)/s$ is admissible and $p_h(th)=\bar p_{t+1}$.
\item Let $p\in\mathcal P$ and $z(s)=sp(s)$. Suppose that in each period $t$ a player chooses an action maximizing $D_t(a)=z_a(th)/h-n_{t-1}(a)$, where $n_{t-1}(a)$ counts her past uses of $a$. The deficit $D_t(a)$ thus measures how far action $a$ lags behind its target. Then $|n_t(a)-z_a(th)/h|\le m$ for all $a$ and $t$, and hence $|p_{i,t+1}(a)-p(th)(a)|\le m/t$.
\end{enumerate}
\end{lemma}

\begin{proof}
(a) The function $z_h$ is nondecreasing, and its components sum to $s$. By \eqref{eq:state_step} with $\theta_t=1/t$, $\bar p_{t+1}=n_t/t$.

(b) The components of $D_t$ sum to $t-(t-1)=1$, so the largest is at least $1/m$. As $z$ is nondecreasing, a deficit can decrease only if its action is chosen, and then by at most $1$, to no less than $1/m-1$. Since $D_1\ge0$, induction gives $D_t(a)\ge-1$, and therefore $D_t(a)=1-\sum_{b\ne a}D_t(b)\le m$. Finally, \im{n_t(a)-\frac{z_a(th)}h=\frac{z_a((t+1)h)-z_a(th)}h-D_{t+1}(a)}, where the first term on the right is in $[0,1]$ and $D_{t+1}(a)\in[-1,m]$. Since $m\ge2$, the claim follows.
\end{proof}

\subsection{Cumulative memory}

\begin{theorem}\label{thm:main}
Let $\theta_t=1/t$.
\begin{enumerate}[(a)]
\item For every joint trajectory $\mathbf a$, $\liminf_{T\to\infty}\bar U^T(\mathbf a)\le\Phi(y^*)$.
\item If every player's action frequencies converge to $y\in\simplex$, then $U_i^T\to\Phi(y)$ for every $i$. Such trajectories exist (i.i.d.\ draws from $y$, or the counting rule of Lemma~\ref{lem:tracking} with $p\equiv y$ and $h=1$). Hence $\sup_{\mathbf a}\liminf_T\bar U^T(\mathbf a)=\Phi(y^*)$, whatever the number of players.
\end{enumerate}
\end{theorem}

\noindent\emph{Intuition and implication.} With cumulative memory, nothing is forgotten. Every use leaves a permanent mark on the action's frequency. Resting the action cannot undo this mark, and using other actions can only dilute it. In the long run, therefore, what matters is the share of each action and not the order in which the actions are used. When memory is long and the horizon has no known end, effort is best spent on choosing the right shares, which a simple counting rule then implements.

\begin{proof}
(a) Here $1/\theta_t=t$ and $\bar U^T=\frac1T\sum_{t\le T}U_t$. In Lemma~\ref{lem:identity}, $\Phi(\bar p_t)\le\Phi(y^*)$, $V_t\ge0$ and $R_t\le(\gamma+\delta)\ubar/t$. Summation by parts gives \im{\sum_{t=1}^Tt(Q_{t+1}-Q_t)=TQ_{T+1}-\sum_{t=1}^TQ_t}. Summing the identity over $t\le T$, dividing by $T$, and using $\sum_{t\le T}1/t\le1+\ln T$, we obtain
\begin{equation}\label{eq:main_bound}
\bar U^T\le\Phi(y^*)+\bigl(Q_{T+1}-\bar Q_T\bigr)+\frac{(\gamma+\delta)\ubar(1+\ln T)}T,\qquad \bar Q_T=\frac1T\sum_{t\le T}Q_t .
\end{equation}
Here $\bar Q_T$ is the running average of the potential.
It remains to show that $\liminf_T(Q_{T+1}-\bar Q_T)\le0$. Suppose to the contrary that this fails. Then there are $\eta>0$ and $T_0$ such that $Q_{T+1}-\bar Q_T\ge\eta$ for all $T\ge T_0$. The running average satisfies \im{\bar Q_{T+1}=\frac{T\bar Q_T+Q_{T+1}}{T+1}=\bar Q_T+\frac{Q_{T+1}-\bar Q_T}{T+1}}, so $\bar Q_{T+1}\ge \bar Q_T+\eta/(T+1)$ for $T\ge T_0$. As the harmonic series diverges, $\bar Q_T\to\infty$, which contradicts $|\bar Q_T|\le2\ubar$. Taking $\liminf$ in \eqref{eq:main_bound} now gives $\liminf_T\bar U^T\le\Phi(y^*)$.

(b) Since $p_{i,t}(a)$ is the frequency of $a$ before period $t$, we have $p_{i,t}\to y$ and therefore $\bar p_t\to y$. Set $\varepsilon_t(a)=\gamma\bigl(p_{i,t}(a)-y(a)\bigr)+\delta\bigl(\bar p_t(a)-y(a)\bigr)$, so that $\varepsilon_t(a)\to0$ and \im{u_{i,t}=u(a_{i,t})\bigl(1-(\gamma+\delta)y(a_{i,t})-\varepsilon_t(a_{i,t})\bigr)}. Let $f_T^i(a)=\frac1T\sum_{t\le T}\mathbf 1_{\{a_{i,t}=a\}}$, which tends to $y(a)$. Averaging over $t\le T$ and grouping by actions,
\[
U_i^T=\sum_au(a)\Bigl[f_T^i(a)\bigl(1-(\gamma+\delta)y(a)\bigr)-\frac1T\sum_{t\le T}\mathbf 1_{\{a_{i,t}=a\}}\varepsilon_t(a)\Bigr].
\]
The last sum is at most $\frac1T\sum_{t\le T}|\varepsilon_t(a)|$ in absolute value, which vanishes because $\varepsilon_t(a)\to0$. Hence \im{U_i^T\to\sum_au(a)y(a)\bigl(1-(\gamma+\delta)y(a)\bigr)=\Phi(y)}. Taking $y=y^*$ shows that the bound in (a) is attained, which proves the last claim.
\end{proof}

\subsection{Finite horizons}\label{sec:finite}

Theorem~\ref{thm:main} concerns a single strategy profile of the infinitely repeated game. Suppose now that the planner knows the final date $T$ and may choose the strategies accordingly. Let $\theta_t=1/t$, write $c=\gamma+\delta$, and let $\mathcal V_T=\max_{\mathbf a}\bar U^T(\mathbf a)$. For $p\in\mathcal P_1$, define
\begin{equation}\label{eq:H}
H(p)=\ip{p(1)}{\one}-\frac c2\nrmsq{p(1)}-\frac c2\int_0^1\nrmsq{p(s)}\,ds .
\end{equation}
Thus $\mathcal V_T$ is the best average payoff over $T$ periods, and $H(p)$ is its limit along the path $p$. This limit equals the value of the final mix, less a penalty on the final state and a penalty on all the states passed through on the way.

\begin{theorem}[Finite horizon]\label{thm:finite}
Let $\theta_t=1/t$.
\begin{enumerate}[(a)]
\item $H$ has a unique maximizer $p^*$ on $\mathcal P_1$. Let $H^*=H(p^*)$.
\item There is a constant $K$, depending only on $m$, $c$ and $\ubar$, such that $|\mathcal V_T-H^*|\le K(1+\ln T)/T$ for all $T$, all $N$ and all initial states.
\item If $u$ is constant, then $H^*=\Phi(y^*)$. If $u$ is not constant, then $H^*>\Phi(y^*)$.
\end{enumerate}
\end{theorem}

\noindent\emph{Intuition and implication.} With a known end date, timing matters because an early use enters the frequency of all later periods, whereas a use near the end affects only a few of them. The planner therefore spreads her use over several actions early on and lets the best action take over toward the end, when adding frequency is cheapest. Hence, when action values differ, a planner who knows the final date should vary the mix over time. A steady mix then leaves value on the table, however long the horizon.

\begin{proof}
(a) Existence follows from the compactness of admissible functions and dominated convergence. Uniqueness follows because the set $\mathcal P_1$ is convex and $H$ is strictly concave on it.

(b) By Lemma~\ref{lem:identity}, $U_t=\Phi(\bar p_t)-\gamma V_t+t(Q_{t+1}-Q_t)+R_t$. Summation by parts, as in \eqref{eq:main_bound}, and the equality $\Phi(\bar p_t)-\gamma V_t-Q_t=-\frac c2\nrmsq{\bar p_t}-\frac\gamma2V_t$ give the exact representation
\begin{equation}\label{eq:finite_rep}
\begin{aligned}
\bar U^T={}&\ip{\bar p_{T+1}}{\one}-\frac c2\nrmsq{\bar p_{T+1}}-\frac c{2T}\sum_{t\le T}\nrmsq{\bar p_t}\\
&-\frac\gamma2\Bigl(V_{T+1}+\frac1T\sum_{t\le T}V_t\Bigr)+\frac1T\sum_{t\le T}R_t .
\end{aligned}
\end{equation}
Note that $0\le\sum_{t\le T}R_t\le c\,\ubar(1+\ln T)$. Moreover, every $p\in\mathcal P_1$ satisfies $\frac d{ds}\nrmsq{p}=\frac2s\ip{p}{x-p}$ and $|\ip{p}{x-p}|\le\ubar$. Hence $\nrmsq{p(s)}$ differs from $\nrmsq{p(k/T)}$ by at most $2\ubar/k$ for $s\in[k/T,(k+1)/T]$, $k\ge1$.

\emph{Upper bound.} Take any trajectory and let $p_h$ be as in Lemma~\ref{lem:tracking}(a) with $h=1/T$, so that $p_h(k/T)=\bar p_{k+1}$. Then
\[
\int_0^1\nrmsq{p_h(s)}\,ds\le\frac1T\sum_{k=1}^{T-1}\nrmsq{p_h(k/T)}+\frac{\ubar\,(3+2\ln T)}T\le\frac1T\sum_{t\le T}\nrmsq{\bar p_t}+\frac{\ubar\,(3+2\ln T)}T .
\]
Dropping the terms that involve $V_t$ in \eqref{eq:finite_rep} therefore gives
\[
\bar U^T\le H(p_h)+\frac{c\,\ubar}T\Bigl(\frac52+2\ln T\Bigr)\le H^*+\frac{c\,\ubar}T\Bigl(\frac52+2\ln T\Bigr).
\]

\emph{Lower bound.} Let all players follow the rule of Lemma~\ref{lem:tracking}(b) with $p=p^*$ (extended admissibly beyond $s=1$, which is not used) and $h=1/T$. Then $V_t=0$ for $t\ge2$, $V_1\le\ubar$, and $|\bar p_{t+1}(a)-p^*(t/T)(a)|\le m/t$ for $t\le T$. It follows that the first two terms of \eqref{eq:finite_rep} differ from their values at $p^*(1)$ by at most $(m^2+cm)\,\ubar/T$, and that
\[
\frac1T\sum_{t\le T}\nrmsq{\bar p_t}\le\int_0^1\nrmsq{p^*(s)}\,ds+\frac{\ubar}T\bigl[1+2(m+1)(1+\ln T)\bigr].
\]
Since $R_t\ge0$ and $\gamma V_1/(2T)\le\ubar/(2T)$, this gives $\bar U^T\ge H^*-K'(1+\ln T)/T$ for a constant $K'$ that depends only on $m$, $c$ and $\ubar$.

(c) If $u\equiv\ubar$, then $\ip{p}{\one}=\ubar$ and $\nrmsq{p}\ge\ubar/m$ for all $p\in\simplex$, so $H\le\ubar(1-c/m)=\Phi(y^*)$, with equality at $p\equiv y^*$. Suppose that $u$ is not constant. The constant path $y^*$ has $H(y^*)=\Phi(y^*)$, and for $p=y^*+\varepsilon w$, \im{H(p)=\Phi(y^*)+\varepsilon L-\varepsilon^2\,\frac c2\Bigl(\nrmsq{w(1)}+\int_0^1\nrmsq{w}\,ds\Bigr)}, where $L=\ip{w(1)}{\one-cy^*}-c\int_0^1\ip{w(s)}{y^*}\,ds$. It is therefore enough to find an admissible perturbation with $L>0$. Let $B=\operatorname{supp}y^*$.

\emph{Case 1 ($u$ is not constant on $B$).} On $B$ we have $u(a)\bigl(1-2c\,y^*(a)\bigr)=\sigma$, so $u\,y^*$ is not constant on $B$. Choose $a,a'\in B$ with $u(a)y^*(a)>u(a')y^*(a')$ and let $v=e_a-e_{a'}$. Then $b:=\ip{v}{y^*}>0$ and $\ip{v}{\one}=2cb$. Take $w(s)=sv$. The path is admissible for small $\varepsilon$, since $(sp)'=y^*+2\varepsilon sv$, and $L=2cb-cb-cb/2=cb/2>0$.

\emph{Case 2 ($u\equiv u_0$ on $B$).} Then $B\ne A$ and $y^*$ is uniform on $B$. Fix $a\notin B$. The first-order condition gives $u(a)\le u_0(1-2c/|B|)$. Let $w(s)=k(s)(e_a-y^*)$ with $k(s)=\min\{1,s_0/s\}$, $s_0<1$. The path is admissible for $\varepsilon\le1$, since $(sp)'$ equals $y^*+\varepsilon(e_a-y^*)$ for $s<s_0$ and $y^*$ for $s>s_0$. Put $\beta=cu_0/|B|$ and $d=u_0-u(a)-\beta\ge\beta>0$. Then \im{L=-d\,k(1)+\beta\int_0^1k(s)\,ds=s_0\bigl[-d+\beta\bigl(1+\ln(1/s_0)\bigr)\bigr]}, which is positive for small $s_0$.
\end{proof}

\begin{remark}[The $\limsup$]\label{rem:limsup}
The value $H^*$ is also the largest $\limsup$ that a single strategy profile achieves, that is, $\sup_{\mathbf a}\limsup_T\bar U^T(\mathbf a)=H^*$. The inequality $\le$ follows from $\bar U^T\le\mathcal V_T$. For the converse, take $T_k=2^{k^2}$ and, for $T_k<t\le T_{k+1}$, let all players maximize $T_{k+1}z_a(t/T_{k+1})-n_{t-1}(a)$, where $z(s)=sp^*(s)$. The argument of Lemma~\ref{lem:tracking}(b) shows that these deficits are $O(T_k)$, so the states are within $O(T_k/t)$ of $p^*(t/T_{k+1})$. Since $T_k/T_{k+1}\to0$, \eqref{eq:finite_rep} gives $\bar U^{T_{k+1}}\to H^*$. Hence, when $u$ is not constant, stationary play is not optimal for the $\limsup$, and the $\liminf$ criterion is essential in Theorem~\ref{thm:main}.
\end{remark}

\subsection{Geometric memory}

\begin{theorem}[Geometric memory]\label{thm:expmemory}
Let $\theta_t\equiv\theta\in(0,1]$, let $\mathcal V_\theta=\sup_{\mathbf a}\limsup_{T\to\infty}\bar U^T(\mathbf a)$, and let \im{\kappa_\theta=\min\Bigl\{1,\ \frac{1-1/m}{2(1-\theta)}\Bigr\}\quad(\theta<1),\ \kappa_1=1}. Thus $\mathcal V_\theta$ is the best long-run payoff under forgetting rate $\theta$, and $\kappa_\theta$ is the constant in the bound on its excess over $\Phi(y^*)$.
\begin{enumerate}[(a)]
\item For every $N$,
\[
\Phi(y^*)\le \mathcal V_\theta\le\Phi(y^*)+\theta\kappa_\theta(\gamma+\delta)\ubar ,
\]
and i.i.d.\ draws from $y^*$ attain $\lim_T\bar U^T=\Phi(y^*)$ almost surely.
\item The constant is asymptotically sharp. If $u\equiv\ubar$, then
\[
\lim_{\theta\to0}\frac{\mathcal V_\theta-\Phi(y^*)}{\theta}=\frac{m-1}{2m}(\gamma+\delta)\ubar .
\]
\end{enumerate}
\end{theorem}

\noindent\emph{Intuition and implication.} When customers forget, an action that has been rested regains some of its value. If they forget quickly, even a short rest helps, and a well-planned rotation can earn noticeably more than a steady mix. If they forget slowly, a short rest changes little, and a steady mix is nearly optimal.

\begin{proof}
(a) \emph{First bound.} With $\theta_t\equiv\theta$ the increments of $Q$ telescope. Summing Lemma~\ref{lem:identity} over $t\le T$, dividing by $T$, and using $\Phi(\bar p_t)\le\Phi(y^*)$, $V_t\ge0$ and $R_t\le\theta(\gamma+\delta)\ubar$,
\[
\bar U^T\le\Phi(y^*)+\theta(\gamma+\delta)\ubar+\frac{Q_{T+1}-Q_1}{\theta T}.
\]
Since $|Q_{T+1}-Q_1|\le4\ubar$, the last term vanishes as $T\to\infty$.

\emph{Second bound.} Let $\theta<1$. Take a subsequence of horizons along which $\bar U^T$ tends to its $\limsup$ and all the time averages below converge. Denote the limits of these averages by $\mathbb E$. Summing \eqref{eq:state_step} over $t\le T$ shows that $p_{i,T+1}-p_{i,1}=\theta\sum_{t\le T}(x_{i,t}-p_{i,t})$. The left-hand side is bounded, so $\mathbb Ex_i=\mathbb Ep_i=:y_i$. Next,
\[
\nrmsq{p_{i,t+1}}-\nrmsq{p_{i,t}}=2\theta\ip{x_{i,t}-p_{i,t}}{p_{i,t}}+\theta^2\nrmsq{x_{i,t}-p_{i,t}} .
\]
The left-hand side again telescopes to a bounded sum, so its time average vanishes. Writing $D_i$ for the mean squared distance between the action played and the state, we obtain
\begin{equation}\label{eq:stationary_identity}
\mathbb E\ip{x_i}{p_i}=\mathbb E\nrmsq{p_i}-\tfrac\theta2D_i,\qquad D_i:=\mathbb E\nrmsq{x_i-p_i}.
\end{equation}
Since $x_{i,t}$ is a unit vector, $\nrmsq{x_{i,t}}=\ip{x_{i,t}}{\one}$. Expanding the square and using \eqref{eq:stationary_identity},
\[
D_i=\mathbb E\nrmsq{x_i}-2\,\mathbb E\ip{x_i}{p_i}+\mathbb E\nrmsq{p_i}=\ip{y_i}{\one}-\mathbb E\nrmsq{p_i}+\theta D_i ,
\]
that is, $(1-\theta)D_i=\ip{y_i}{\one}-\mathbb E\nrmsq{p_i}$. By Jensen's inequality, $\mathbb E\nrmsq{p_i}\ge\nrmsq{y_i}$, and hence
\[
D_i\le\frac{\sum_au(a)y_i(a)(1-y_i(a))}{1-\theta}\le\frac{(1-1/m)\,\ubar}{1-\theta},
\]
where the last step uses $\sum_ay_i(a)^2\ge1/m$.
The population state obeys the same recursion with $\bar x_t$, so \eqref{eq:stationary_identity} holds for $(\bar x,\bar p)$ with $\bar D:=\mathbb E\nrmsq{\bar x-\bar p}$. Since $\nrmsq{\bar x_t}\le\ip{\bar x_t}{\one}$, the same argument gives $(1-\theta)\bar D\le\ip{\bar y}{\one}-\mathbb E\nrmsq{\bar p}$, with $\bar y=\mathbb E\bar p$, and hence the same upper bound on $\bar D$. We now average $u_{i,t}=\ip{x_{i,t}}{\one}-\gamma\ip{x_{i,t}}{p_{i,t}}-\delta\ip{x_{i,t}}{\bar p_t}$ over players and time, and apply \eqref{eq:stationary_identity} to $(x_i,p_i)$ and to $(\bar x,\bar p)$. This gives
\[
\begin{aligned}
\limsup_{T}\bar U^T={}&\ip{\bar y}{\one}-\frac\gamma N\sum_i\mathbb E\nrmsq{p_i}-\delta\,\mathbb E\nrmsq{\bar p}
+\frac\theta2\Bigl(\frac\gamma N\sum_iD_i+\delta\bar D\Bigr)\\
\le{}&\Phi(\bar y)+\frac{\theta(1-1/m)}{2(1-\theta)}(\gamma+\delta)\ubar ,
\end{aligned}
\]
where we used $\frac1N\sum_i\nrmsq{p_{i,t}}\ge\nrmsq{\bar p_t}$ and $\mathbb E\nrmsq{\bar p}\ge\nrmsq{\bar y}$. Finally, $\Phi(\bar y)\le\Phi(y^*)$.

\emph{Lower bound.} Let all players draw i.i.d.\ from $y^*$. The states $p_{i,t}$ and $\bar p_t$ depend only on past draws, so the conditional expectation of $u_{i,t}$ given the past is $\ip{y^*}{\one}-\gamma\ip{y^*}{p_{i,t}}-\delta\ip{y^*}{\bar p_t}$. The differences between $u_{i,t}$ and these expectations are bounded martingale differences, so their time average vanishes almost surely. By the strong law of large numbers, $\frac1T\sum_{t\le T}x_{i,t}\to y^*$ almost surely. Since $\sum_{t\le T}(x_{i,t}-p_{i,t})=(p_{i,T+1}-p_{i,1})/\theta$ is bounded, also $\frac1T\sum_{t\le T}p_{i,t}\to y^*$. Hence $\bar U^T\to\ip{y^*}{\one}-(\gamma+\delta)\nrmsq{y^*}=\Phi(y^*)$.

(b) If $u\equiv\ubar$, then $y^*$ is uniform and $\Phi(y^*)=\ubar\bigl(1-\frac{\gamma+\delta}m\bigr)$. Let all players cycle through $1,2,\dots,m$ in phase, so that $\bar p_t=p_{i,t}$. The states converge to a periodic regime. In this regime, the action about to be played was last used $m,2m,3m,\dots$ periods ago, so its weight in the state is
\[
w_\theta=\sum_{k\ge0}\theta(1-\theta)^{m-1+km}=\frac{\theta(1-\theta)^{m-1}}{1-(1-\theta)^m}.
\]
The average payoff is therefore $\ubar\bigl(1-(\gamma+\delta)w_\theta\bigr)$. Using $(1-\theta)^{m-1}=1-(m-1)\theta+O(\theta^2)$ and $1-(1-\theta)^m=m\theta\bigl(1-\frac{m-1}2\theta+O(\theta^2)\bigr)$, we find $w_\theta=\frac1m-\frac{m-1}{2m}\theta+O(\theta^2)$. Consequently,
\[
\mathcal V_\theta-\Phi(y^*)\ge(\gamma+\delta)\ubar\Bigl(\frac1m-w_\theta\Bigr)=\frac{m-1}{2m}(\gamma+\delta)\ubar\,\theta+O(\theta^2).
\]
This bounds the $\liminf$ of $(\mathcal V_\theta-\Phi(y^*))/\theta$ from below. For small $\theta$ we have $\kappa_\theta=(1-1/m)/(2(1-\theta))\to\frac{m-1}{2m}$, so part (a) gives the matching upper bound on the $\limsup$.
\end{proof}

The gain from non-stationary play is therefore of order $\theta$, and the factor $\frac{m-1}{2m}$ cannot be improved as $\theta\to0$ (Table~\ref{tab:memory} shows the bound at finite $\theta$). With short memory, the gain can be large. If $u\equiv\ubar$ and $\theta=1$, the cycle above earns $\ubar$, compared with $\Phi(y^*)=\ubar(1-(\gamma+\delta)/m)$. Long memory is therefore essential to Theorem~\ref{thm:main}.

\subsection{Discounting}\label{sec:discounting}
Let $W_\lambda(\mathbf a)=(1-\lambda)\sum_{t\ge1}\lambda^{t-1}U_t$, $\lambda\in(0,1)$, be the normalized discounted average payoff, where the trajectory may depend on $\lambda$. Whether stationary play remains optimal as $\lambda\to1$ depends on the memory. Write $c=\gamma+\delta$, $F(s,p)=s\ip{p}{\one}-\frac c2(1+s)\nrmsq{p}$, and for $p\in\mathcal P$ let \im{J(p)=\int_0^\infty e^{-s}F\bigl(s,p(s)\bigr)\,ds}. Here $s=(1-\lambda)t$ is time measured on the scale of the planner's patience, and $e^{-s}$ is the weight that discounting gives to that time.

The function $F(s,p)$ is the value of holding the state $p$ at time $s$, once the effect of the state on both current and later payoffs is taken into account. It is not the payoff earned in that period. To see what it contains, recall that $\Phi(p)=\ip{p}{\one}-c\nrmsq p$ is the payoff at a frozen state, and let $Q(p)=\ip{p}{\one}-\frac c2\nrmsq p$ be the potential of Lemma~\ref{lem:identity} without its dispersion term. Then $F(s,p)=\Phi(p)+(s-1)\,Q(p)$. The first term is what the state yields in the period itself. The second term arises because an action played now moves the state by only $1/t$ under cumulative memory. The payoff of period $t$ then differs from the static value by $t$ times the change in the potential, up to a vanishing remainder (Lemma~\ref{lem:identity} with $1/\theta_t=t$). After discounting, this correction enters with weight $s-1$ on the potential, so a good state is worth more at later dates ($s>1$) and less at earlier ones. Since $s$ has mean $1$ under the weight $e^{-s}$, the correction averages out for a constant state. Accordingly, $F(1,p)=\Phi(p)$, and $J(y)=\Phi(y)$ for a constant path $y$.

Away from $s=1$, the best state changes with time. The maximizer of $F(s,\cdot)$, defined next, has penalty coefficient $c(1+s)/s$. This coefficient falls from $\infty$ at $s=0$ to $c$ as $s\to\infty$, and it equals $2c$, the coefficient of $y^*$, at $s=1$. The best state thus moves from a spread-out mix early on toward the more concentrated mix $x_c$ later, where $x_c$ denotes the mix $x_\alpha$ of \eqref{eq:waterfilling} with $\alpha=c$. Let $q_s=x_{c(1+s)/s}$ be the maximizer of $F(s,\cdot)$ over $\simplex$ ($q_0=\lim_{s\to0}q_s$), and set $J^*=\int_0^\infty e^{-s}F(s,q_s)\,ds$. This is the value that the planner would obtain if she could be in the best state at every time. In fact, past actions build the state only gradually, and the constraint $p\in\mathcal P$ expresses this restriction.

\begin{theorem}[Discounting]\label{thm:discount}
\begin{enumerate}[(a)]
\item (Geometric memory.) If $\theta_t\equiv\theta$, then \[\limsup_{\lambda\to1}\sup_{\mathbf a}W_\lambda(\mathbf a)\le\Phi(y^*)+\theta\kappa_\theta c\,\ubar,\] with $\kappa_\theta$ as in Theorem~\ref{thm:expmemory}.
\item (Cumulative memory.) If $\theta_t=1/t$, then $J$ has a unique maximizer on $\mathcal P$ and
\[
\lim_{\lambda\to1}\sup_{\mathbf a}W_\lambda(\mathbf a)=J^{\max}:=\max_{p\in\mathcal P}J(p).
\]
\item $J^{\max}\le J^*$, with equality if $x_c$ has full support.
\item If $u$ is constant, then $J^{\max}=\Phi(y^*)$. If $u$ is not constant, then $J^{\max}>\Phi(y^*)$.
\end{enumerate}
\end{theorem}

\noindent\emph{Intuition and implication.} Discounting gives early periods more weight than late ones, which breaks the equal treatment of all dates behind Theorem~\ref{thm:main}. A patient planner who discounts should therefore vary the mix over time whenever action values differ. Under geometric memory, by contrast, the gain from varying the mix is at most $\theta\kappa_\theta(\gamma+\delta)\ubar$ (part (a)). This bound shrinks to zero as $\theta\to0$, so a longer memory leaves a smaller gap.

\begin{proof}
Write $\mathbb E_\lambda g=(1-\lambda)\sum_{t\ge1}\lambda^{t-1}g_t$ for the discounted average of a sequence $g$. For every bounded sequence $g$, \im{\bigl|\mathbb E_\lambda(g_{t+1}-g_t)\bigr|\le2(1-\lambda)\sup_t|g_t|}. To see this, rearrange the sum to obtain $\mathbb E_\lambda(g_{t+1}-g_t)=(1-\lambda)\bigl[-g_1+\sum_{t\ge2}(\lambda^{t-2}-\lambda^{t-1})g_t\bigr]$, and the differences $\lambda^{t-2}-\lambda^{t-1}$ are nonnegative and sum to $1$.

(a) We repeat the proof of Theorem~\ref{thm:expmemory}(a) with $\mathbb E_\lambda$ in place of time averages. For the first bound, applying $\mathbb E_\lambda$ to Lemma~\ref{lem:identity} gives \im{W_\lambda\le\Phi(y^*)+\theta c\,\ubar+\frac{\mathbb E_\lambda(Q_{t+1}-Q_t)}\theta}, where the last term is $O((1-\lambda)/\theta)$. For the second bound, the two relations obtained there by telescoping, $\mathbb Ex_i=\mathbb Ep_i$ and \eqref{eq:stationary_identity}, now hold up to errors of order $(1-\lambda)/\theta$, and so do their counterparts for $(\bar x,\bar p)$. Jensen's inequality applies to $\mathbb E_\lambda$, whose weights sum to one. All error terms are uniform over trajectories, so both bounds carry over as $\lambda\to1$.

(b) Existence of a maximizer follows from the compactness of admissible functions and dominated convergence, and uniqueness from the strict concavity of $J$ on the convex set $\mathcal P$. Put $s_t=(1-\lambda)t$. Here $1/\theta_t=t$, so we need the discounted sum of $t(Q_{t+1}-Q_t)$. Collecting the coefficient of each $Q_t$, we obtain
\[
\begin{aligned}
\mathbb E_\lambda\bigl[t(Q_{t+1}-Q_t)\bigr]&=(1-\lambda)\sum_{t\ge1}\bigl[\lambda^{t-2}(t-1)-\lambda^{t-1}t\bigr]Q_t
=(1-\lambda)\sum_{t\ge1}\lambda^{t-2}(s_t-1)Q_t\\
&=\frac1\lambda\,\mathbb E_\lambda\bigl[(s_t-1)Q_t\bigr]=\mathbb E_\lambda\bigl[(s_t-1)Q_t\bigr]+O(1-\lambda),
\end{aligned}
\]
since $\mathbb E_\lambda s_t=1$ and $Q_t$ is bounded. Moreover, $\mathbb E_\lambda R_t\to0$, because $R_t\le c\,\ubar/t$. Apply $\mathbb E_\lambda$ to Lemma~\ref{lem:identity} and add the static term $\Phi(\bar p_t)-\gamma V_t$ to $(s_t-1)Q_t$. This sum satisfies
\[
\Phi(\bar p_t)-\gamma V_t+(s_t-1)Q_t=s_t\ip{\bar p_t}{\one}-\frac c2(1+s_t)\nrmsq{\bar p_t}-\frac\gamma2(1+s_t)V_t .
\]
The first two terms on the right are $F(s_t,\bar p_t)$. Therefore, uniformly over trajectories,
\begin{equation}\label{eq:disc_rep}
W_\lambda=\mathbb E_\lambda\Bigl[F(s_t,\bar p_t)-\frac\gamma2(1+s_t)V_t\Bigr]+o(1).
\end{equation}

\emph{Upper bound.} Let $h=1-\lambda$ and let $p_h$ be as in Lemma~\ref{lem:tracking}(a), so that $p_h(s_t)=\bar p_{t+1}$. For $t\ge2$, $|\bar p_{t+1}(a)-\bar p_t(a)|\le1/t$, and $\mathbb E_\lambda[(1+s_t)/t]\to0$. Hence \eqref{eq:disc_rep} and $V_t\ge0$ give $W_\lambda\le\mathbb E_\lambda F\bigl(s_t,p_h(s_t)\bigr)+o(1)$. Take $\lambda_n\to1$ and trajectories whose values tend to $\limsup_{\lambda\to1}\sup_{\mathbf a}W_\lambda$. Along a subsequence, the functions $z_h$ converge uniformly on compact sets to $z(s)=sp(s)$ with $p\in\mathcal P$. On every interval $[s_{\min},S]$ with $0<s_{\min}<S$, the paths $p_h$ converge uniformly to $p$, and $(1-\lambda)\sum\lambda^{t-1}F(s_t,p_h(s_t))$, summed over $s_t\in[s_{\min},S]$, is a Riemann sum that tends to $\int_{s_{\min}}^Se^{-s}F(s,p(s))\,ds$. The contributions of $s_t<s_{\min}$ and of $s_t>S$ are uniformly small when $s_{\min}$ is small and $S$ is large, because $F$ grows at most linearly in $s$. Hence the limit is $J(p)\le J^{\max}$.

\emph{Lower bound.} Let all players follow the rule of Lemma~\ref{lem:tracking}(b) with $h=1-\lambda$ and $p$ the maximizer of $J$. Then $V_t=0$ for $t\ge2$ and $\bar p_{t+1}=p(s_t)+O(m/t)$. By \eqref{eq:disc_rep} and the same estimates, $W_\lambda\to J(p)=J^{\max}$.

(c) The inequality holds because $F(s,p(s))\le F(s,q_s)$ for every path. Suppose that $x_c$ has full support. We check that $p(s)=q_s$ is admissible. Let $\pi(a)=u(a)^{-1}/\sum_bu(b)^{-1}$ and $d=\one-m\pi$, whose components sum to zero. By \eqref{eq:waterfilling}, a full-support solution with coefficient $\alpha$ is $x_\alpha=\pi+d/\alpha$. With $\alpha=c(1+s)/s\ge c$ this gives $q_s=\pi+g(s)d$, where $g(s)=\frac{s}{c(1+s)}$. Differentiating, $(sq_s)'=\pi+\omega\,d$ with \im{\omega=(sg(s))'=\frac{s(2+s)}{c(1+s)^2}\in[0,1/c)}. The vector $\pi+\omega\,d$ is affine in $\omega$, equals $\pi$ at $\omega=0$ and $x_c$ at $\omega=1/c$, and hence belongs to $\simplex$.

(d) If $u\equiv\ubar$, then $q_s$ is uniform and \im{J^*=\ubar\int_0^\infty e^{-s}\Bigl(s-\frac c{2m}(1+s)\Bigr)ds=\ubar\Bigl(1-\frac cm\Bigr)=\Phi(y^*)}, and the constant path $p\equiv y^*$ attains it. Let $u$ be non-constant. Since $J(y^*)=\Phi(y^*)$, it suffices to find an admissible path with $J(p)>J(y^*)$. Take $p=y^*+\varepsilon w_s$ with $w_s$ bounded. Because $F(s,\cdot)$ is quadratic, \im{J(p)=J(y^*)+\varepsilon L-\varepsilon^2\,\frac c2\int_0^\infty e^{-s}(1+s)\nrmsq{w_s}\,ds}, where \im{L=\int_0^\infty e^{-s}\bigl[s\ip{w_s}{\one}-c(1+s)\ip{w_s}{y^*}\bigr]ds}. It is therefore enough to find a path with $L>0$ and then to take $\varepsilon>0$ small. Let $B=\operatorname{supp}y^*$.

\emph{Case 1 ($u$ is not constant on $B$).} Choose $v$, with $b=\ip{v}{y^*}>0$, as in Case 1 of the proof of Theorem~\ref{thm:finite}, and let $w_s=\frac{s}{1+s}v$. The path is admissible for small $\varepsilon$, since $(sp)'=y^*+\varepsilon\,\frac{s(2+s)}{(1+s)^2}\,v$. The first-order condition of $y^*$ gives $\ip{v}{\one}=2cb$. Hence
\[
L=cb\int_0^\infty e^{-s}\,\frac{s}{1+s}\,\bigl[2s-(1+s)\bigr]ds=cb\int_0^\infty e^{-s}(s-1)\frac{s}{1+s}\,ds .
\]
The last integral is the covariance of $X$ and $X/(1+X)$ for a standard exponential variable $X$, whose mean is $1$. It is positive because $x/(1+x)$ is increasing.

\emph{Case 2 ($u\equiv u_0$ on $B$).} Then $B\ne A$, and $y^*$ is uniform on $B$. Take $a\notin B$, $k(s)=\min\{1,s_0/s\}$ with $s_0<1$, and $w_s=k(s)(e_a-y^*)$. The path is admissible for $\varepsilon\le1$, since $(sp)'$ equals $y^*+\varepsilon(e_a-y^*)$ for $s<s_0$ and $y^*$ for $s>s_0$. Here $\ip{w_s}{\one}=k(s)\bigl(u(a)-u_0\bigr)$ and $\ip{w_s}{y^*}=-k(s)\,u_0/|B|$, so
\[
L=\frac{cu_0}{|B|}\int_0^\infty e^{-s}k\,ds-\Bigl(u_0-u(a)-\frac{cu_0}{|B|}\Bigr)\int_0^\infty e^{-s}sk\,ds .
\]
The first integral is at least $\int_{s_0}^1e^{-s}\,\frac{s_0}s\,ds\ge e^{-1}s_0\ln(1/s_0)$. The second is at most $s_0$, because $sk(s)\le s_0$. The first term therefore dominates by a factor of order $\ln(1/s_0)$, and $L>0$ for small $s_0$.
\end{proof}

The gain from discounting does not conflict with Theorem~\ref{thm:main}, which concerns the $\liminf$ of the undiscounted average. Nor does it conflict with Theorem~\ref{thm:expmemory}, which holds $\theta$ fixed, because under $\theta_t=1/t$ the state keeps moving on the time scale $1/(1-\lambda)$ of discounting. In the example of Section~\ref{sec:or_application}, $x_c$ does not have full support. There $J^*=1.710$, while a numerical solution of the concave program gives $J^{\max}=1.704$, about $3.7\%$ above $\Phi(y^*)=1.644$.

\section{Extensions of the Base Model}\label{sec:extensions}

We extend the base model in three directions. Section~\ref{sec:path_structure} describes the shape of the optimal strategy when the final date is known (Theorem~\ref{thm:finite}). Section~\ref{sec:dynamic_toll} carries the per-use charge of Proposition~\ref{prop:stationary}(5) over from the stationary game to the repeated game. Section~\ref{sec:spillovers} allows fatigue and congestion to spill over across actions. Each proof builds on the corresponding argument for the base model.

\subsection{The structure of the optimal finite-horizon path}\label{sec:path_structure}

The water-filling solution gives shares only to the actions whose marginal value is highest. The optimal path obeys the same rule at every date, with a marginal value that accounts for all later periods.

\begin{proposition}[Structure of the optimal path]\label{prop:path_structure}
Let $p^*\in\mathcal P_1$ be the maximizer of $H$ in \eqref{eq:H}, let $z^*(s)=sp^*(s)$, and let $\xi^*(s)=\frac{d}{ds}z^*(s)$ be the mix played at time $s$ (defined for almost every $s$). For $a\in A$ and $r\in(0,1]$ define
\[
\mu_a(r)=u(a)\Bigl(1-c\,p^*_a(1)-c\int_r^1\frac{p^*_a(s)}{s}\,ds\Bigr),\qquad\bar\mu(r)=\max_{b\in A}\mu_b(r).
\]
\begin{enumerate}[(1)]
\item (Optimality condition.) Take any $p\in\mathcal P_1$, let $x=(sp)'$, and define $\mu$ as above with $p$ in place of $p^*$. Then $p=p^*$ if and only if, for almost every $r$, $x(r)$ gives positive weight only to actions with $\mu_a(r)=\bar\mu(r)$.
\item (Inverse-value proportionality.) Suppose that $\mu_a=\bar\mu$ for all $a$ in a set $S$ on an open interval $I\subseteq(0,1]$. Then, for every $r\in I$, $u(a)p^*_a(r)$ is the same for all $a\in S$, and, for almost every $r\in I$, $u(a)\xi^*_a(r)$ is the same for all $a\in S$ (the common values may depend on $r$).
\item (Initial phase.) Suppose that on $(0,s_1)$ exactly the actions in $S$ attain $\bar\mu$. Then, for all $a\in S$ and $r\in(0,s_1)$,
\[
p^*_a(r)=\xi^*_a(r)=\frac{u(a)^{-1}}{\sum_{b\in S}u(b)^{-1}} .
\]
\item (Dropping order.) For every $a\in A$ there is a date $s_a\in(0,1]$ such that $\mu_a(r)=\bar\mu(r)$ if and only if $r\le s_a$. If $u(a)<u(b)$, then $s_a<s_b$. If $u(a)=u(b)$, then $s_a=s_b$. If $u(a)=\ubar$, then $s_a=1$. For almost every $r\in(0,1]$, the actions in use are those in $S(r)=\{a:s_a>r\}$, with shares $\xi^*_a(r)=u(a)^{-1}/\sum_{b\in S(r)}u(b)^{-1}$.
\end{enumerate}
\end{proposition}

\noindent\emph{Meaning of $\mu_a(r)$.} The quantity $\mu_a(r)$ is the marginal value of using action $a$ at time $r$. It equals the value $u(a)$, less the penalty (scaled by $u(a)$) that this use adds to the final state and to all later states. The largest of these marginal values is $\bar\mu(r)$.

\noindent\emph{Intuition and implication.} An early use is penalized for longer than a late one, so the best action is the one to leave for the end. In the optimal schedule, actions are used together at the beginning, in shares inversely proportional to their values, and they are then dropped in increasing order of value.

\begin{proof}
(1) In terms of $z(s)=sp(s)$, \im{H=\ip{z(1)}{\one}-\frac c2\nrmsq{z(1)}-\frac c2\int_0^1\frac{\nrmsq{z(s)}}{s^2}\,ds}. As in the proof of Theorem~\ref{thm:finite}(a), $H$ is concave on the convex set $\mathcal P_1$. Let $z^*$ denote the path being tested (the argument uses only its admissibility). Then $z^*$ is optimal if and only if the directional derivative of $H$ at $z^*$ toward every admissible $\tilde z$ is nonpositive. Let $\tilde x=\tilde z'$, $v=\tilde x-\xi^*$ and $w(s)=\tilde z(s)-z^*(s)=\int_0^sv(r)\,dr$. The derivative is \im{\ip{\one-cz^*(1)}{w(1)}-c\int_0^1\frac{\ip{z^*(s)}{w(s)}}{s^2}\,ds}. Since $0\le z^*_a(s)\le s$ and $|w_a(s)|\le2s$, the integrand is bounded, and Fubini's theorem gives
\[
\int_0^1\frac{z^*_a(s)}{s^2}\int_0^sv_a(r)\,dr\,ds=\int_0^1v_a(r)\int_r^1\frac{p^*_a(s)}{s}\,ds\,dr .
\]
Hence the derivative equals $\int_0^1\sum_a\mu_a(r)\bigl(\tilde x_a(r)-\xi^*_a(r)\bigr)\,dr$. It is nonpositive for every measurable $\tilde x:(0,1]\to\simplex$ if and only if $\xi^*(r)$ maximizes $\sum_a\mu_a(r)x_a$ over $\simplex$ for almost every $r$.

(2) Since $p^*$ is continuous on $(0,1]$, each $\mu_a$ is continuously differentiable there, with $\mu_a'(r)=c\,u(a)p^*_a(r)/r$. On $I$ we have $\mu_a=\bar\mu$ for $a\in S$, so $u(a)p^*_a(r)=r\bar\mu'(r)/c$ is the same for all $a\in S$. Differentiating $r\,u(a)p^*_a(r)=u(a)z^*_a(r)$ gives the claim for $\xi^*$.

(3) By (1), only actions in $S$ are used before $s_1$, so $\sum_{a\in S}p^*_a(r)=1$. By (2), $u(a)p^*_a(r)=k(r)$ for $a\in S$. Summing $p^*_a=k/u(a)$ over $S$ gives $k=\bigl(\sum_{b\in S}u(b)^{-1}\bigr)^{-1}$. The path is therefore constant on $(0,s_1)$, so $\xi^*=p^*$ there.

(4) Write $z^*_a(r)=rp^*_a(r)$ and $M_a=\{r\in(0,1]:\mu_a(r)=\bar\mu(r)\}$, which is closed in $(0,1]$. By (1), action $a$ is almost never used outside $M_a$, so $z^*_a$ is constant on every interval that does not meet $M_a$. Consider the variable $w=-1/r$, which increases with $r$. Since $\mu_a'(r)=c\,u(a)z^*_a(r)/r^2$, the derivative of $\mu_a$ with respect to $w$ is $c\,u(a)z^*_a$. This derivative is nondecreasing, so $\mu_a$ is convex in $w$, and so is the maximum $\bar\mu$.

\emph{Every action is maximal at dates arbitrarily close to $0$.} Suppose that this fails for some action $a$. Then $z^*_a$ is constant near $0$, and it equals $0$ there because $z^*_a(r)\le r$. Hence $\mu_a$ is constant near $0$, and $\bar\mu\ge\mu_a$ is bounded below there. Let $b$ be any action. If $\int_0^1p^*_b(s)/s\,ds=\infty$, then $\mu_b(r)\to-\infty$ as $r\to0$, so $b$ is not maximal near $0$. It is then unused near $0$, so $p^*_b=0$ there, which contradicts the divergence of the integral. Hence $\int_0^1p^*_b(s)/s\,ds<\infty$ for every $b$. This is impossible, because $\sum_b\int_r^1p^*_b(s)/s\,ds=\ln(1/r)\to\infty$.

\emph{The set $M_a$ is an interval.} Suppose that $r_1<r_2$ belong to $M_a$ and that no point of $(r_1,r_2)$ does. Then $z^*_a$ is constant on $(r_1,r_2)$, so $\mu_a$ is affine in $w$ there and $\bar\mu-\mu_a$ is convex in $w$. This difference vanishes at $r_1$ and $r_2$, so it is nonpositive between them. Hence $\mu_a=\bar\mu$ on $(r_1,r_2)$, a contradiction. Together with the previous step, this gives $M_a=(0,s_a]$ for some $s_a\in(0,1]$.

\emph{Shares.} Between two consecutive dates of the form $s_a$, the set of maximal actions is constant and equal to $S(r)$. By (1), only these actions are used, and by (2), $u(a)\xi^*_a(r)$ is the same for all of them. Since the shares sum to $1$, the formula follows. In particular, every action $a$ is used at almost every date before $s_a$.

\emph{Order.} Let $a\ne b$ and suppose that $s_b\le s_a$. By (2) and continuity, $u(a)p^*_a=u(b)p^*_b$ on $(0,s_b]$. After $s_b$, the function $z^*_b$ is constant and $z^*_a$ is nondecreasing. Hence $u(a)p^*_a\ge u(b)p^*_b$ on $[s_b,1]$. If $s_b<s_a$, the inequality is strict on $(s_b,1]$, because $a$ is used just after $s_b$. Since $\mu_a(s_b)=\mu_b(s_b)$,
\[
u(a)-u(b)=c\Bigl(u(a)p^*_a(1)-u(b)p^*_b(1)+\int_{s_b}^1\frac{u(a)p^*_a(s)-u(b)p^*_b(s)}s\,ds\Bigr)\ge0,
\]
with strict inequality if $s_b<s_a$. Therefore $u(a)<u(b)$ implies $s_a<s_b$, and $u(a)=u(b)$ implies $s_a=s_b$. Finally, some action is maximal at $r=1$, so the largest of the dates $s_a$ equals $1$, and by the order just proved it is attained by every action with $u(a)=\ubar$.
\end{proof}

\paragraph{The example.} For $u=(3,2,1)$ and $c=0.7$, consider the strategy that uses the shares $(\frac2{11},\frac3{11},\frac6{11})$ for $r<s_1$, the shares $(\frac25,\frac35,0)$ for $s_1<r<s_2$, and only the first action for $r>s_2$. The dates at which actions are dropped solve $\mu_3(s_1)=\mu_1(s_1)$ and $\mu_2(s_2)=\mu_1(s_2)$. Solving these equations numerically gives $s_1\approx0.189$ and $s_2\approx0.621$.
We now verify that this path satisfies the optimality condition of part~(1). Recall that $\mu_a'(r)=c\,u(a)p^*_a(r)/r$ at every $r\in(0,1]$.
On $(s_2,1]$,
only action $1$ is used, so $p^*_3(r)=\frac{6}{11}\frac{s_1}{r}$,
$p^*_2(r)=\frac{3}{11}\frac{s_1}{r}+\frac{3}{5}\frac{s_2-s_1}{r}$, and $p^*_1(r)=1-p^*_2(r)-p^*_3(r)$. Since $p^*_1(r)$
is strictly increasing on $(s_2,1]$ while $p^*_2(r)$ and $p^*_3(r)$ are strictly decreasing,
we have $u(1)p^*_1(r)>u(2)p^*_2(r)$ and $u(1)p^*_1(r)>u(3)p^*_3(r)$ for
all $r\in(s_2,1]$. Indeed, at $r=s_2^+$ the values $u(1)p^*_1$ and $u(2)p^*_2$ coincide by construction of the $(s_1,s_2)$ phase, and for $r>s_2$, $u(1)p^*_1(r)$ rises
while $u(2)p^*_2(r)$ falls. Similarly, $u(2)p^*_2(r)>u(3)p^*_3(r)$ for all $r>s_1$ because $u(2)p^*_2=u(3)p^*_3$ on $(0,s_1]$,
after which action $3$ is dropped while action $2$ continues to be used on $(s_1,s_2]$.
Consequently, $\mu_1'(r)>\mu_2'(r)>\mu_3'(r)$ on $(s_2,1]$.
Since $\mu_1(s_2)=\mu_2(s_2)$, integrating forward yields $\mu_1(r)>\mu_2(r)$ for all $r\in(s_2,1]$. Similarly, $\mu_1(s_1)=\mu_2(s_1)=\mu_3(s_1)$
and $\mu_1'(r)\ge\mu_2'(r)>\mu_3'(r)$ on $(s_1,1]$ yield $\mu_1(r)>\mu_3(r)$ for all $r\in(s_1,1]$.
On $(s_1,s_2]$, actions $1$ and $2$ satisfy $u(1)p^*_1(r)=u(2)p^*_2(r)$ (so $\mu_1'(r)=\mu_2'(r)$ and hence $\mu_1(r)=\mu_2(r)$ throughout $[s_1,s_2]$), while $u(3)p^*_3(r)<u(1)p^*_1(r)$ implies $\mu_3(r)<\mu_1(r)$ on $(s_1,s_2]$.
Finally, on $(0,s_1]$, all three actions satisfy $u(a)p^*_a(r)=\frac{6}{11}$,
so $\mu_1'(r)=\mu_2'(r)=\mu_3'(r)$ and thus $\mu_1(r)=\mu_2(r)=\mu_3(r)$
throughout $(0,s_1]$. Therefore,
at every $r\in(0,1]$, $\xi^*(r)$ places positive weight only on actions attaining $\bar\mu(r)$,
confirming that the path is the unique maximizer of $H$, with value $H=1.769$. This is the strategy described in
Section~\ref{sec:or_application}.

\subsection{Per-use charges in the repeated game}\label{sec:dynamic_toll}

Proposition~\ref{prop:stationary}(5) concerns players who take the population frequencies as given. In the repeated game with $N$ players, each player moves these frequencies with weight $1/N$, and the charge must be adjusted accordingly. We consider profiles of pure oblivious strategies (Section~\ref{sec:model}), such as the counting rule of Lemma~\ref{lem:tracking}. A deviation by one player then does not change the actions of the others. The deviating player herself may use any strategy.

\begin{proposition}[Per-use charges in the repeated game]\label{prop:dynamic_toll}
Let $\theta_t=1/t$. Suppose that each player pays the per-use charge \im{\tau_N(a)=\delta\Bigl(1-\frac1N\Bigr)u(a)y^*(a)}, and evaluates her payoffs net of the charge, $\tilde u_{i,t}=u_{i,t}-\tau_N(a_{i,t})$, by $\liminf_T\tilde U_i^T$, where $\tilde U_i^T=\frac1T\sum_{t\le T}\tilde u_{i,t}$. Then every profile of pure oblivious strategies in which each player's frequencies converge to $y^*$ is a Nash equilibrium of the repeated game. If, moreover, each of these strategies is either a fixed sequence of actions or the counting rule of Lemma~\ref{lem:tracking} with $p\equiv y^*$ and $h=1$, then the profile is a subgame-perfect equilibrium.
\end{proposition}

\noindent\emph{Intuition and implication.} In the repeated game, a player's own action moves the population frequencies with weight $1/N$. She therefore already internalizes a fraction $1/N$ of the congestion that she causes, and the charge needs to cover only the remaining $1-1/N$. A single constant per-use charge, fixed in advance, thus sustains the planner's mix.

\begin{proof}
If $N=1$, then $\tau_N=0$ and the claim is Theorem~\ref{thm:main}. Let $N\ge2$, fix player $i$, and let $\bar p_{-i,t}=\frac1{N-1}\sum_{j\ne i}p_{j,t}$, which tends to $y^*$. Since $\bar p_t=\frac1Np_{i,t}+\frac{N-1}N\bar p_{-i,t}$, \im{\tilde u_{i,t}=\tilde v^\top x_{i,t}-\tilde\gamma\ip{x_{i,t}}{p_{i,t}}-\varepsilon_t(a_{i,t})}, where $\tilde\gamma=\gamma+\delta/N$, $\tilde v(a)=u(a)-2\delta(1-\frac1N)u(a)y^*(a)$ and $\varepsilon_t(a)=\delta(1-\frac1N)u(a)\bigl(\bar p_{-i,t}(a)-y^*(a)\bigr)$. In words, $\tilde\gamma$ adds to fatigue the player's own share of congestion, $\tilde v$ is the value of an action net of the charge and of the others' congestion at $y^*$, and $\varepsilon_t$ is the error that arises because the others are not yet at $y^*$. Apply \eqref{eq:lin}, with $\tilde v$ in place of the linear coefficient, and \eqref{eq:quad}, as in the proof of Lemma~\ref{lem:identity}. This gives
\[
\tilde u_{i,t}=\tilde\Phi(p_{i,t})+t\,(\tilde Q_{t+1}-\tilde Q_t)+\tilde R_t-\varepsilon_t(a_{i,t}),\qquad0\le\tilde R_t\le\frac{\tilde\gamma\,\ubar}t,
\]
with $\tilde\Phi(x)=\tilde v^\top x-\tilde\gamma\nrmsq x$ and $\tilde Q_t=\tilde v^\top p_{i,t}-\frac{\tilde\gamma}2\nrmsq{p_{i,t}}$. The gradient of $\tilde\Phi$ at $y^*$ is
\[
\tilde v-2\tilde\gamma\,G_uy^*=G_u\one-2(\gamma+\delta)G_uy^*,
\]
which is the gradient of $\Phi$ at $y^*$. Since $\tilde\Phi$ is strictly concave, $y^*$ is its unique maximizer on $\simplex$. Summing by parts as in \eqref{eq:main_bound}, we obtain
\[
\tilde U_i^T\le\tilde\Phi(y^*)+\Bigl(\tilde Q_{T+1}-\frac1T\sum_{t\le T}\tilde Q_t\Bigr)+\frac{\tilde\gamma\,\ubar(1+\ln T)}T+\frac1T\sum_{t\le T}\max_a|\varepsilon_t(a)| .
\]
The last term vanishes. The sequence $\tilde Q_t$ is bounded, so the harmonic-series argument in the proof of Theorem~\ref{thm:main}(a) shows that the bracket has a nonpositive $\liminf$. Hence $\liminf_T\tilde U_i^T\le\tilde\Phi(y^*)$ for every deviation. If player $i$'s frequencies converge to $y^*$, the argument of Theorem~\ref{thm:main}(b) shows that $\tilde U_i^T\to\tilde\Phi(y^*)$.

\emph{Subgame perfection.} Fix an arbitrary history up to period $t_0$ and consider the subgame that starts there. We first show that the frequencies of every player $j$ who follows her strategy still converge to $y^*$. For a fixed sequence, the continuation has limit frequencies $y^*$, and the finite history has a vanishing weight. For the counting rule, the deficits $D_t(a)=t\,y^*(a)-n_{t-1}(a)$ sum to $1$ for every history. For $t\ge t_0$, the chosen action has a deficit of at least $1/m$, so it falls no lower than $1/m-1$, and the other deficits do not decrease. Hence $D_t(a)\ge\min\{D_{t_0}(a),1/m-1\}$. The deficits are therefore bounded below and, as they sum to $1$, also above, so that $n_{t-1}(a)/t\to y^*(a)$. Now apply the bound above to the whole trajectory, consisting of the history followed by any continuation of player $i$. It uses only $\bar p_{-i,t}\to y^*$, and the first $t_0-1$ periods do not affect $\liminf_T\tilde U_i^T$. No continuation therefore gives player $i$ more than $\tilde\Phi(y^*)$, and her own strategy attains this value. (If $N=1$, the same follows from Theorem~\ref{thm:main}, since a finite history does not affect the $\liminf$.) Hence the strategies form a Nash equilibrium in every subgame.
\end{proof}

Subgame perfection is obtained here without punishments, since the other players do not react to a deviation. It rests on the $\liminf$ criterion and on cumulative memory, under which any finite history eventually has no effect.

\subsection{Cross-action spillovers}\label{sec:spillovers}

\paragraph{The idea of spillover.} In the base model, an action is worn out only by its own past use. In practice, similar actions share the same appeal. For example, customers who have seen many coupons also value a similar discount less. A \emph{spillover} is this effect of past use of one action on the value of another. It is recorded by the off-diagonal entries of the matrices below. A positive entry means that the two actions are close substitutes, so that using one wears out the other. A negative entry means that they are complements, so that using one helps the other. When both matrices are diagonal there are no spillovers, which is the base model. The same interpretation holds for congestion, through the use of the actions by other players.

Let $M$ be a symmetric positive-definite $m\times m$ matrix that represents own fatigue, and let $C$ be a symmetric positive-semidefinite $m\times m$ matrix that represents congestion. Let $u\in\R^m$, and let \im{u_{i,t}=x_{i,t}^\top u-x_{i,t}^\top Mp_{i,t}-x_{i,t}^\top C\bar p_t}. The base model is the case $M=\gamma G_u$, $C=\delta G_u$. The entry $M_{ab}$ is the loss that past use of action $b$ causes to action $a$ through own fatigue, and $C_{ab}$ is the corresponding loss through congestion. Write $G=M+C$, $\|x\|_M^2=x^\top Mx$ (similarly for $C$ and $G$), \im{\Phi_G(x)=u^\top x-\|x\|_G^2}, and let $y_G$ be the unique maximizer of $\Phi_G$ on $\simplex$. Thus $G$ is the total spillover matrix, $\Phi_G(x)$ is the payoff per period when every player uses the mix $x$, and $y_G$ is the planner's best constant mix. In general there is no water-filling formula for $y_G$, but $y_G$ solves a concave quadratic program.

\subsubsection{The exact identity}

Redefine $V_t=\frac1N\sum_i\|p_{i,t}-\bar p_t\|_M^2$ and \im{Q_t=u^\top\bar p_t-\tfrac12\|\bar p_t\|_G^2-\tfrac12V_t}.

As before, $V_t$ measures the dispersion of the states, now in the norm defined by the fatigue matrix $M$, and $Q_t$ is the potential.

\begin{lemma}[Identity with spillovers]\label{lem:general_identity}
Under \eqref{eq:state_step}, for every joint trajectory and every $t\ge1$,
\[
U_t=\Phi_G(\bar p_t)-V_t+\frac{Q_{t+1}-Q_t}{\theta_t}+R_t,
\]
where
\[
R_t=\frac{\theta_t}2\Bigl(\frac1N\sum_i\|x_{i,t}-p_{i,t}\|_M^2+\|\bar x_t-\bar p_t\|_C^2\Bigr)\in\bigl[0,\ \theta_t\bigl(\|M\|_{\rm op}+\|C\|_{\rm op}\bigr)\bigr].
\]
Here $\|Z\|_{\rm op}=\max_{\|v\|_2=1}\|Zv\|_2$ is the operator norm of a matrix $Z$, where $\|\cdot\|_2$ is the Euclidean norm. For the matrices $M$ and $C$, it equals the largest eigenvalue.
\end{lemma}

\begin{proof}
We follow the proof of Lemma~\ref{lem:identity}. Equation \eqref{eq:lin} holds with $u^\top$ as the linear functional. Since $M$ is symmetric, \eqref{eq:quad} becomes
\[
x_{i,t}^\top Mp_{i,t}=\|p_{i,t}\|_M^2+\frac{\|p_{i,t+1}\|_M^2-\|p_{i,t}\|_M^2}{2\theta_t}-\frac{\theta_t}2\|x_{i,t}-p_{i,t}\|_M^2,
\]
and the same holds for $(\bar x_t,\bar p_t)$ with $C$. Average over $i$, use $\frac1N\sum_i\|p_{i,t}\|_M^2=\|\bar p_t\|_M^2+V_t$, and group the terms as before. The bound on $R_t$ follows from $\|v\|_Z^2\le\|Z\|_{\rm op}\|v\|_2^2$ for $Z\in\{M,C\}$ and $\|x-p\|_2^2\le2$ on $\simplex$.
\end{proof}

\subsubsection{Stationary play, final dates and discounting under long memory}

For $p\in\mathcal P_1$ and $p\in\mathcal P$, respectively, define \im{H_G(p)=u^\top p(1)-\tfrac12\|p(1)\|_G^2-\tfrac12\int_0^1\|p(s)\|_G^2\,ds} and \im{J_G(p)=\int_0^\infty e^{-s}\Bigl(s\,u^\top p(s)-\tfrac12(1+s)\|p(s)\|_G^2\Bigr)ds}. These functions correspond to the objectives $H$ and $J$ of the base model. They give the limit payoff of the path $p$ with a known final date and under patient discounting, respectively.

\begin{theorem}[Cumulative memory with spillovers]\label{thm:spill_main}
Let $\theta_t=1/t$.
\begin{enumerate}[(a)]
\item $\sup_{\mathbf a}\liminf_T\bar U^T(\mathbf a)=\Phi_G(y_G)$, attained whenever every player's frequencies converge to $y_G$.
\item $H_G$ has a unique maximizer on $\mathcal P_1$, with value $H_G^*$, and $|\mathcal V_T-H_G^*|\le K(1+\ln T)/T$, where $K$ does not depend on $T$, $N$ or the initial states.
\item $J_G$ has a unique maximizer on $\mathcal P$, and $\lim_{\lambda\to1}\sup_{\mathbf a}W_\lambda(\mathbf a)=J_G^{\max}:=\max_{\mathcal P}J_G$.
\end{enumerate}
\end{theorem}

\noindent\emph{Intuition and implication.} The state is still the vector of accumulated frequencies, so what matters in the long run is again the overall mix and not its timing. With cumulative memory and no known end, a steady mix is optimal, and it is now computed with the full matrix of spillovers. With a known end date or with discounting, the value is again that of a concave program over paths of frequencies.

\begin{proof}
(a) The sequences $Q_t$ and $V_t$ are bounded, $V_t\ge0$ because $M$ is positive definite, and $R_t=O(1/t)$. The proof of Theorem~\ref{thm:main}(a) therefore applies with Lemma~\ref{lem:general_identity} in place of Lemma~\ref{lem:identity}. Attainment follows as in Theorem~\ref{thm:main}(b), with $\varepsilon_t=M(p_{i,t}-y_G)+C(\bar p_t-y_G)\to0$.

(b) Since $\Phi_G(\bar p_t)-V_t-Q_t=-\frac12\|\bar p_t\|_G^2-\frac12V_t$, summation by parts gives
\[
\bar U^T=u^\top\bar p_{T+1}-\tfrac12\|\bar p_{T+1}\|_G^2-\frac1{2T}\sum_{t\le T}\|\bar p_t\|_G^2-\tfrac12\Bigl(V_{T+1}+\frac1T\sum_{t\le T}V_t\Bigr)+\frac1T\sum_{t\le T}R_t,
\]
which is the analogue of \eqref{eq:finite_rep}. Since $G$ is positive definite, $H_G$ is strictly concave. Along an admissible path, $\frac d{ds}\|p\|_G^2=\frac2s\,p^\top G(x-p)$, where $|p^\top G(x-p)|\le2\max_{a,b}|G_{ab}|$. The two bounds in the proof of Theorem~\ref{thm:finite}(b) then go through with constants that depend only on $m$, $u$, $M$ and $C$.

(c) Define $F_G(s,p)=s\,u^\top p-\frac12(1+s)\|p\|_G^2$. The computation leading to \eqref{eq:disc_rep} gives \im{W_\lambda=\mathbb E_\lambda\Bigl[F_G(s_t,\bar p_t)-\tfrac12(1+s_t)V_t\Bigr]+o(1)}. The function $F_G(s,\cdot)$ is strictly concave and grows at most linearly in $s$. The upper and lower bounds in the proof of Theorem~\ref{thm:discount}(b) therefore apply without change.
\end{proof}

\subsubsection{When do timing gains arise?}

In the base model, a known final date or discounting brings a strict gain exactly when $u$ is not constant (Theorem~\ref{thm:finite}(c) and Theorem~\ref{thm:discount}(d)). With spillovers, this is no longer the right condition. Let $y=y_G$, $B=\operatorname{supp}y$ and $g=Gy$. The first-order condition of $y$ reads $u(a)-2g(a)=\sigma-\nu(a)$, where $\nu(a)\ge0$ and $\nu=0$ on $B$. Here $B$ is the set of actions that the best constant mix uses, and $g(a)$ is the penalty that this mix puts on action $a$. The number $\sigma$ is the marginal value common to the actions in use, and $\nu(a)$ is the amount by which the marginal value of an unused action falls short of
$\sigma$.

\begin{theorem}[Strict gains with spillovers]\label{thm:spill_gain}
The following three statements are equivalent.
\begin{enumerate}[(i)]
\item $H_G^*=\Phi_G(y_G)$.
\item $J_G^{\max}=\Phi_G(y_G)$.
\item $g$ is constant on $B$, say $g=g_B$ there, and $0\le g(a)-g_B\le\nu(a)$ for every $a\notin B$.
\end{enumerate}
If (iii) fails, then both $H_G^*$ and $J_G^{\max}$ exceed $\Phi_G(y_G)$.
\end{theorem}

\noindent\emph{Intuition and implication.} Timing pays when, at some date, it is worth tilting the mix away from the best steady mix. Condition~(iii) says that this never happens. It requires that the marginal penalties of the actions in use coincide and that each unused action be kept out by a large enough gap in value at every date. Before investing in elaborate timing, the planner can check condition~(iii) on the best steady mix alone.

\begin{proof}
The constant path $p\equiv y$ satisfies $H_G(y)=J_G(y)=\Phi_G(y)$. Hence each of (i) and (ii) says that the constant path is optimal for the corresponding objective. By concavity, this holds if and only if the first-order condition holds at this path.

For $H_G$, the computation in the proof of Proposition~\ref{prop:path_structure}(1), with $G$ in place of $cG_u$, gives $\mu(r)=u-k(r)\,g$ with $k(r)=1+\ln(1/r)$, which ranges over $[1,\infty)$. For $J_G$, let $v=x-y$, so that $p(s)-y=\frac1s\int_0^sv$. By Fubini's theorem, the directional derivative is
\[
\int_0^\infty e^{-s}\bigl[s\,u-(1+s)g\bigr]^\top\bigl(p(s)-y\bigr)\,ds=\int_0^\infty e^{-r}\,v(r)^\top\bigl[u-k(r)\,g\bigr]\,dr,
\]
where $k(r)=1+e^r\int_r^\infty\frac{e^{-s}}s\,ds$ is continuous and ranges over $(1,\infty)$. In both cases, the constant path is optimal if and only if, for all $k>1$, every $a\in B$ maximizes $u(a)-k\,g(a)$. Put $h=2-k<1$. Then $u(a)-k\,g(a)=\sigma+h\,g(a)-\nu(a)$. All $a\in B$ give the same value for every $h<1$ if and only if $g$ is constant on $B$. An action $a\notin B$ gives no more if and only if $h\,(g(a)-g_B)\le\nu(a)$ for all $h<1$, that is, $0\le g(a)-g_B\le\nu(a)$.
\end{proof}

Condition (iii) always holds when $u$ is constant, because $y_G$ then minimizes $\|x\|_G^2$. If $y_G$ has full support, (iii) holds if and only if $u$ is constant, as in the base model. Otherwise, a non-constant $u$ need not produce a gain. For example, let $u=(3,1)$ and \im{G=\bigl(\begin{smallmatrix}1&1\\1&2\end{smallmatrix}\bigr)}. Then $y_G=(1,0)$, $g=(1,1)$ and $\nu=(0,2)$, so $H_G^*=J_G^{\max}=\Phi_G(y_G)=2$. Always using the first action is therefore optimal in the limit, both for long known horizons and for patient discounting. This cannot happen in the base model, since there $g(a)=0$ outside $B$.

\subsubsection{The optimal path with spillovers}

\begin{proposition}\label{prop:spill_path}
Let $p^*$ maximize $H_G$, let $\xi^*(s)=\frac{d}{ds}\bigl(s\,p^*(s)\bigr)$ be the mix played at time $s$ (defined for almost every $s$), and let \im{\mu(r)=u-G\,p^*(1)-G\int_r^1\frac{p^*(s)}s\,ds}. Part (1) of Proposition~\ref{prop:path_structure} holds as stated. If the actions in $S$ all maximize $\mu_a$ on an open interval $I$, then $(Gp^*(r))_a$, and almost everywhere $(G\xi^*(r))_a$, are the same for all $a\in S$. In an initial phase in which exactly the actions in $S$ are maximal and no other action is used,
\[
p^*_S=\xi^*_S=\frac{G_{SS}^{-1}\one}{\one^\top G_{SS}^{-1}\one},
\]
where $G_{SS}$ is the block of $G$ indexed by $S$, that is, the spillovers among the actions in use, and $p^*_S$, $\xi^*_S$ are the components of $p^*$, $\xi^*$ on $S$.
\end{proposition}

\noindent\emph{Intuition and implication.} The rule of the base model carries over in its general form, in which the marginal penalties are equalized across the actions in use. When actions do not interact, this rule reduces to inverse-value proportionality. In general, the initial shares depend on the whole spillover block $G_{SS}$ and not only on the values.

\begin{proof}
Replace $cG_u$ by $G$ in the proof of parts (1)--(3) of Proposition~\ref{prop:path_structure}. In part (2), $\mu_a'(r)=(Gp^*(r))_a/r$. In part (3), $G_{SS}p^*_S=k\,\one$ and $\one^\top p^*_S=1$.
\end{proof}

\subsubsection{Geometric memory}

For a symmetric positive-semidefinite matrix $Z$ let
\[
d_Z=\max_{a,b}\|e_a-e_b\|_Z^2,\qquad\rho_Z=\max_{y\in\simplex}\Bigl(\sum_aZ_{aa}y(a)-\|y\|_Z^2\Bigr).
\]
Here $d_Z$ is the largest squared distance between two actions, measured by $Z$. The number $\rho_Z$ is the largest variance of a random action. Indeed, if action $a$ is drawn with probability $y(a)$, then the expression in parentheses is the expectation of $\|e_a-y\|_Z^2$. Both quantities measure how far a single action can be from the state.

\begin{theorem}[Geometric memory with spillovers]\label{thm:spill_exp}
Let $\theta_t\equiv\theta\in(0,1]$ and let $\mathcal V_\theta$ be as in Theorem~\ref{thm:expmemory}. Then
\[
\Phi_G(y_G)\le \mathcal V_\theta\le\Phi_G(y_G)+\frac\theta2\sum_{Z\in\{M,C\}}\min\Bigl\{d_Z,\ \frac{\rho_Z}{1-\theta}\Bigr\},
\]
where the minimum is $d_Z$ if $\theta=1$. The same upper bound holds for $\limsup_{\lambda\to1}\sup_{\mathbf a}W_\lambda(\mathbf a)$.
\end{theorem}

\noindent\emph{Intuition and implication.} The closer substitutes the actions are (small $d_Z$), the smaller the gain from timing, since rotating between close substitutes buys little recovery.

\begin{proof}
We follow the proof of Theorem~\ref{thm:expmemory}(a). The bound with $d_Z$ comes from summing Lemma~\ref{lem:general_identity}, since $\|x-p\|_Z^2\le d_Z$ for a vertex $x$, and also for an average $x$ of vertices and an average $p$ of states. For the bound with $\rho_Z$, \eqref{eq:stationary_identity} holds with $M$ in place of the inner product, and for $(\bar x,\bar p)$ with $C$. The one change concerns the square of an action, which is now $\|e_a\|_M^2=M_{aa}$. Hence, with $y_i=\mathbb Ex_i=\mathbb Ep_i$, \im{(1-\theta)D_i=\sum_aM_{aa}y_i(a)-\mathbb E\|p_i\|_M^2\le\rho_M}. For the population, convexity gives $\|\bar x_t\|_C^2\le\sum_aC_{aa}\bar x_t(a)$, so $(1-\theta)\bar D\le\rho_C$. The rest of the argument, including the lower bound by i.i.d.\ draws from $y_G$, is unchanged. The discounted case follows as in Theorem~\ref{thm:discount}(a).
\end{proof}

The gain from non-stationary play is therefore still at most of order $\theta$. In the base model, $\rho_M+\rho_C\le(\gamma+\delta)\ubar(1-1/m)$, which recovers Theorem~\ref{thm:expmemory}(a). We do not claim that the constant is sharp for general $M$ and $C$.

\subsubsection{Equilibrium and per-use charges}

Let $x^*$ now denote a symmetric stationary equilibrium with spillovers, and let
\[
\chi=\max_{v\ne0}\frac{v^\top Cv}{v^\top(2M+C)v}<1 .
\]
The number $\chi$ measures the weight of congestion, which a player ignores, relative to the penalties that she takes into account. It is evaluated in the direction where this weight is largest.

\begin{proposition}\label{prop:spill_stationary}
\begin{enumerate}[(1)]
\item The equilibrium $x^*$ exists, is unique, and maximizes $u^\top x-\|x\|^2_{M+C/2}$ on $\simplex$.
\item $\|x^*-y_G\|_C\le\chi\|y_G\|_C$ and $0\le\Phi_G(y_G)-\Phi_G(x^*)\le\chi\,\|x^*\|_C\,\|y_G\|_C$.
\item With the per-use charge $\tau=Cy_G$ in the stationary game, $y_G$ is a symmetric stationary equilibrium.
\item In the repeated game with $\theta_t=1/t$ and the per-use charge $\tau_N=(1-1/N)\,Cy_G$, every profile of pure oblivious strategies with frequencies converging to $y_G$ is a Nash equilibrium under the $\liminf$ criterion. It is subgame perfect if the strategies are fixed sequences or the counting rule with $p\equiv y_G$.
\end{enumerate}
\end{proposition}

\noindent\emph{Intuition and implication.} As in the base model, a player who chooses on her own ignores the congestion that she causes. The decentralized mix departs from the planner's mix by an amount governed by the weight $\chi$ of congestion among the penalties. The per-use charge $Cy_G$ is the marginal congestion cost at the planner's mix. In the repeated game this charge is scaled by $1-1/N$, since a player already internalizes a $1/N$ share of the congestion that she causes.

\begin{proof}
(1) As in Proposition~\ref{prop:stationary}(1), a symmetric equilibrium is characterized by $(u-(2M+C)x)^\top(\zeta-x)\le0$ for all $\zeta\in\simplex$. This is the first-order condition of the stated strictly concave program.

(2) Let $d=y_G-x^*$. Adding the two first-order conditions, as in Proposition~\ref{prop:stationary}(4), gives $\|d\|^2_{2M+C}\le-y_G^\top Cd\le\|y_G\|_C\|d\|_C$. Since $\|d\|_C^2\le\chi\|d\|^2_{2M+C}$, the first bound follows. Next, \im{\Phi_G(y_G)-\Phi_G(x^*)=\bigl(u-(2M+C)x^*\bigr)^\top d-x^{*\top}Cd-\|d\|_G^2\le\|x^*\|_C\,\|d\|_C}. For $M=\gamma G_u$ and $C=\delta G_u$ we have $\chi=\delta/(2\gamma+\delta)$, and the bounds reduce to those of the base model.

(3) The gradient condition of the best response with the charge at $x=y_G$ involves the vector $u-2My_G-Cy_G-Cy_G=u-2Gy_G$, as in Proposition~\ref{prop:stationary}(5).

(4) Repeat the proof of Proposition~\ref{prop:dynamic_toll} with $\tilde v=u-2(1-1/N)Cy_G$, with $\tilde M=M+C/N$ in place of $\tilde\gamma G_u$, and with $\varepsilon_t=(1-1/N)\,C(\bar p_{-i,t}-y_G)$. The gradient of $\tilde\Phi(x)=\tilde v^\top x-\|x\|^2_{\tilde M}$ at $y_G$ is $u-2Gy_G$. The argument for subgame perfection is unchanged.
\end{proof}

If $C$ has negative entries, some components of the charge may be negative. Such components are subsidies.

\section{Discussion and Conclusion}\label{sec:discussion}

\paragraph{Implications for operations.} For the retailer of Section~\ref{sec:or_application}, the results separate two decisions. The first concerns the long-run shares of the mechanics. These shares follow from a small concave program, and internal per-use charges can steer the stores to them. The second concerns the timing of the mechanics. Timing deserves attention only when customers forget quickly, when early margins weigh more than later ones, or when the end date is known. With spillovers across mechanics, the charges become $Cy_G$, and a known end date pays only when the condition of Theorem~\ref{thm:spill_gain} fails.

\paragraph{Negative congestion.} The proof of Theorem~\ref{thm:main}(a) uses the quadratic form of the penalties but not
the concavity of $\Phi$. Lemma~\ref{lem:identity} holds for every real $\delta$,
with $|R_t|\le\theta_t(\gamma+|\delta|)\ubar$, and its static term is at most
$\max_{\simplex}\Phi$. The argument therefore covers the case $\delta<0$, which models conformity or
economies of scale. In that case, every trajectory satisfies
$\liminf_T\bar U^T\le\max_{\simplex}\Phi$. By Theorem~\ref{thm:main}(b), constant play at a
maximizer of $\Phi$ attains this value. Stationary play therefore remains
optimal.

The structure of the optimum may change, however. If $\gamma+\delta<0$, then
$\Phi$ is strictly convex. Every maximizer is then a vertex, which means that one action is
played forever. Marginal values are no longer equalized, and the maximizer need
not be unique. The closed forms in Proposition~\ref{prop:stationary} rely on
concavity, and so does its analysis of equilibrium and per-use charges. These results therefore apply
only to the concave case.

\paragraph{Further directions.} Beyond the extensions of Section~\ref{sec:extensions}, several others are natural next steps. They include heterogeneous players
and non-quadratic penalties. Another is absolute (non-normalized) wear with
repair or replacement, which changes the problem qualitatively because
penalties no longer fade with the horizon. Two questions also remain open. The first
is the sharp constant in Theorem~\ref{thm:expmemory} at a fixed $\theta>0$. The
second concerns heterogeneous or stochastic memory.

\end{document}